%% file: VECRarxiv.tex
\documentclass{article}
\usepackage{arxiv}

\usepackage{amsmath}
\usepackage{amsfonts}
\usepackage{bbm}
\usepackage{subfig}
\usepackage[pdftex]{graphicx}
\usepackage{ltablex}
\usepackage{multirow}
\usepackage{booktabs}
\usepackage{caption}
\usepackage{xurl}
\usepackage{xr}
\usepackage{xcolor}
\usepackage{hyperref}
\usepackage{natbib}
\usepackage{enumerate}

\newcommand*\widebar[1]{%
	\begingroup
	\def\mathaccent##1##2{%
		\rel@kern{0.8}%
		\overline{\rel@kern{-0.8}\macc@nucleus\rel@kern{0.2}}%
		\rel@kern{-0.2}%
	}%
	\macc@depth\@ne
	\let\math@bgroup\@empty \let\math@egroup\macc@set@skewchar
	\mathsurround\z@ \frozen@everymath{\mathgroup\macc@group\relax}%
	\macc@set@skewchar\relax
	\let\mathaccentV\macc@nested@a
	\macc@nested@a\relax111{#1}%
	\endgroup
}

\usepackage{titlesec}

\titlespacing*{\section}
{0pt}{2.3ex plus 1ex minus .2ex}{2.3ex plus .2ex}
\titlespacing*{\subsection}
{0pt}{2.3ex plus 1ex minus .2ex}{2.3ex plus .2ex}

\allowdisplaybreaks[1]

\title{Nested trial emulation in the presence of \\ competing risks}

\author{Justin B. DeMonte$^{1}$, Bonnie E. Shook-Sa$^{1,2}$, Paul N. Zivich$^{3}$, and Michael G. Hudgens$^{1}$ \\ \\ 
	$^{1}$Department of Biostatistics, University of North Carolina at Chapel Hill,\\
		Chapel Hill, N.C., U.S.A. \\
	 $^{2}$Nuffield Department of Population Health, University of Oxford, \\
	 Old Road Campus, Oxford OX3 7LF, U.K.\\
$^{3}$Department of Epidemiology, University of North Carolina at Chapel Hill, \\
Chapel Hill, N.C., U.S.A. }

\renewcommand{\headeright}{}
\renewcommand{\undertitle}{}
\renewcommand{\shorttitle}{Nested trial emulation in the presence of competing risks}

\hypersetup{
	pdftitle={Nested trial emulation in the presence of competing risks},
	pdfsubject={stat.ME, stat.AP},
	pdfauthor={Justin B.~DeMonte, Bonnie E.~Shook-Sa, Paul N. Zivich, Michael G.~Hudgens},
	pdfkeywords={Causal inference; Competing risks; Nested trial emulation; Observational studies},
}

\begin{document}
\maketitle
\begin{abstract}
Nested trial emulation (NTE) can be used to estimate the effect of a treatment (or exposure) from observational data.  
This manuscript considers a NTE approach for estimating treatment effects on competing risks outcomes subject to right censoring. 
The proposed approach permits treatment effects to change over two different time scales; 
changes in effect estimates within emulated trials suggest that the treatment effect may vary over time since treatment initiation, while changes in estimates across emulated trials may suggest that the treatment effect varies over calendar time.  
To provide insight into changes in treatment effects over calendar time not attributable to variation in covariate distributions across trial-eligible populations, standardized trial-specific treatment effects are defined with respect to a common covariate distribution.  
An inverse probability weighted estimator of these standardized effects is proposed and shown to be consistent and asymptotically normal.  
Simulation studies demonstrate the finite-sample performance of the proposed estimator under various scenarios. 
The methods are applied to evaluate vaccine effectiveness against COVID-19 outcomes based on an observational database of over 110,000 Italian residents while treating non-COVID-19-related death as a competing event.   
\end{abstract}

\section{Introduction}
\label{p2intro_p2}
Biomedical studies often involve assessing the effect of a treatment on time until occurrence of some event.  
In many applications, the treatment effect of interest may vary over two time scales.  
For example, each year studies are conducted to estimate the effectiveness of seasonal influenza and COVID-19 vaccine formulations.  
These studies aim to detect possible changes in vaccine effectiveness (VE) over calendar time (e.g., due to viral mutations that evade vaccine-induced immunity) or time since vaccination (e.g., due to declining vaccine-induced antibody levels) \citep{Lin}.  
To estimate changes in VE over both time scales, an ideal approach might be to conduct a sequence of randomized trials initiated from different calendar dates, each comparing an active vaccine regimen to a control regimen.  
Variation in effect estimates across the sequence of trials would suggest that the treatment effect is changing over calendar time.  
Changes in within-trial effect estimates would suggest that the treatment effect varies over time since treatment initiation.  
Since conducting such a sequence of randomized trials is generally not feasible, instead observational data can be used to emulate the desired sequence of trials.

Target trial emulation proceeds in two steps.  
The first step involves specifying the protocol for the randomized trial one would like to conduct if it were ethical and feasible to do so.  
In the second step, the available observational database is prepared and analyzed to emulate this target trial.  
In settings where individuals may meet eligibility criteria at more than one time point, nested trial emulation \citep[NTE; ][]{Hernan2005firstNestedTrials} can be employed.  
That is, a sequence of nested randomized trials are emulated, with a new trial beginning at each of a series of calendar time points.  
Individuals in the observational database can be ``enrolled" in multiple emulated trials, provided that they continue to meet eligibility criteria for each subsequent trial.  
Prior uptake of the active treatment regimen is typically among the exclusion criteria so that each sequential trial compares individuals who have just initiated the active treatment with those who are yet to initiate the active regimen \citep{Keogh}.  

When the outcome of interest is time to an event, specification of a causal treatment effect requires consideration of intercurrent events \citep{ICH, hernan2025target} such as loss to follow up, treatment nonadherence, and competing risks.  
For example, death is a competing risk when the outcome of interest is some other event because once an individual has died, they cannot subsequently experience the event.  
Relatively few NTE methods accommodate competing risks, and existing approaches \citep[e.g.,][]{secora2020hyperkalemia,massol2023levosimendan} generally pool data across the emulated trials to estimate a common treatment effect, thereby implicitly assuming treatment-effect homogeneity across trials.  

However, in many settings the treatment effect may be expected to vary across trials, i.e., over calendar time. 
For example, the effect of vaccines against infectious diseases may vary over calendar time due to changes in circulating strains of the virus (e.g., influenza, SARS-CoV-2). 
The effects of behavioral and public health interventions may also be calendar time-dependent. 
For example, the effectiveness of smoking cessation programs may change over calendar time as smoking prevalence declines and the remaining smokers become more resistant to quitting.
Similarly, the effect of weight-loss interventions may vary over calendar time as glucagon-like peptide-1 medication use increases. 
The effects of pharmaceutical drugs may depend on calendar time as well. 
For instance, the effects of statins may vary over time due to changes in baseline cardiovascular risk and use of concomitant therapies.

This manuscript proposes an NTE approach when competing risks are present that does not assume across-trial treatment effect homogeneity. 
The proposed approach entails standardizing treatment effect estimates across emulated trials to control for possible variation in the characteristics of trial eligible individuals over calendar time. 
The remainder of the manuscript is organized as follows.  
The proposed NTE method is developed in Section~\ref{p2methods}.  
In Section~\ref{p2simulation}, the finite-sample performance of the proposed estimator is explored via simulation studies.  
In Section~\ref{p2DataAnalysis}, the methods are employed to estimate VE against severe COVID-19 or COVID-19-related death, with non-COVID-19-related death treated as a competing event, using a large database of Abruzzo, Italy residents \citep{AcutiMartellucci}.  
Section~\ref{p2discussion} concludes with a discussion. 

\section{Methods}
\label{p2methods}

\subsection{Estimands}
\label{p2estimands}
Suppose the goal is to estimate the effectiveness of a sustained treatment strategy (STS) in a setting where the treatment effect may plausibly vary over calendar time, time since treatment initiation, or both.  
If ethical and feasible, one approach is to conduct a series of $m+1$ randomized trials, each comparing an active STS to a control STS, with a new trial initiated each week.  
At the start of each trial, eligible participants would be randomly assigned to an active or control STS and followed for the event of interest.  
Then the treatment effect could be estimated separately for each trial.  

Consider a discrete-time setting. 
Here, weeks are used as the unit of time, although the proposed approach can be applied without modification using any other discrete time unit, provided calendar time and time since trial initiation are expressed in the same units.
Let $l=0, 1,..., \tau$ index calendar time in weeks, and let $j=0, 1, ..., m$ index trial number with $m<\tau$.  
Assume that calendar time zero is aligned with the start of trial zero.  
Then the study period for trial $j$ consists of calendar time points $\{j, j+1, ..., \tau\}$.  
Let $k \in \{0,1,..., \kappa_j\}$ index time in weeks since the start of a given trial, where $\kappa_j=\tau-j$ is the duration of follow up for trial $j$ (in weeks).  

The goal of each trial is to estimate the effect of an active STS of the form $\overline{z}_j=\overline{1}=(1,...,1)$ relative to a control STS of the form $\overline{z}_j=\overline{0}=(0,...,0)$,  
where $z_l$ is an actualization of calendar-time-varying treatment $Z_l$, and an overbar denotes the future of a variable, i.e., $\overline{Z}_j=(Z_{j+1}, Z_{j+2},...,Z_\tau)$.  
Let $E_j$ be the indicator of eligibility for trial $j$, and assume that prior uptake of the active STS is among the trial exclusion criteria; i.e., individuals eligible for trial $j$ must have $Z_l=0$ at all times $l =0,...,j$.  

Suppose the endpoint is time to the event of interest, subject to competing risks.  
Consider the following set of $m+2$ potential outcome pairs.  
For $j \in \{0,..., m\}$, let $T^{\overline{z}_j=\overline{1}}$ denote the potential event time, measured in weeks from calendar time zero, had an individual initiated the active STS at calendar time $j$ and subsequently remained adherent to that STS.  
Let $T^{\overline{z}_0=\overline{0}}$ denote the potential event time, had an individual refrained from initiating the active STS at every calendar time $j \in \{0,..., m\}$ and subsequently remained adherent to the control STS.  
Let $\nu$ denote the number of event types, and define $U^{\overline{z}_j=\overline{1}}$ and $U^{\overline{z}_0=\overline{0}}$ to be the corresponding potential event types, where the event of interest is type $1$ and the competing events are types 2, ..., $\nu$.  

Target estimands corresponding to the sequence of trials described above can be defined using these potential outcomes.  
Let 
$F_j^{\overline1}(k, u, \boldsymbol{x}) = P(T^{\overline{z}_j=\overline{1}} \leq j+k, U^{\overline{z}_j=\overline{1}}=u \mid E_j=1, \boldsymbol{X}=\boldsymbol{x})$ 
denote the conditional cumulative incidence function (CCIF) for a type-$u$ event by time $k$ of trial $j$ under $\overline{z}_j=\overline{1}$, where $\boldsymbol{X}$ is a vector of baseline covariates (measured at calendar time zero).  
Define $F_j^{\overline0}(k,u, \boldsymbol{x}) = P(T^{\overline{z}_0=\overline{0}} \leq j+k, U^{\overline{z}_0=\overline{0}}=u \mid E_j=1, \boldsymbol{X}=\boldsymbol{x})$ analogously. 

Denote the cause-$u$ marginal treatment effect at time $k$ of trial $j$ by 
\begin{equation}
	\label{p2margcauseSpecificEstimand}
	\phi_j(k,u) = g\bigg\{
	\int F_j^{\overline0}(k, u, \boldsymbol{x}) dF_X(\boldsymbol{x}\mid E_j=1), 
	\int F_j^{\overline1}(k, u, \boldsymbol{x}) dF_X(\boldsymbol{x}\mid E_j=1)
	\bigg\},
\end{equation}
where $F_X(\boldsymbol{x}|E_j=1)=P(\boldsymbol{X}\leq \boldsymbol{x} \mid E_j=1 )$, and $g$ is a contrast function
such that $g(a,b)$ equals the null value for the effect measure of interest when 
$a=b$.  
For example, if the target estimand is the cause-$u$ average treatment effect at time $k$ of trial $j$, then $g(a,b)=b-a$, implying 
$\phi_j(k, u) = 
\int F_j^{\overline1}(k, u, \boldsymbol{x}) dF_X(\boldsymbol{x}\mid E_j=1)
- 
\int F_j^{\overline0}(k, u, \boldsymbol{x}) dF_X(\boldsymbol{x}\mid E_j=1).$  
Variation in $\phi_j(k, u)$ over $j$ indicates the cause-$u$ treatment effect is changing over calendar time, whereas variation in $\phi_j(k, u)$ over $k$ conveys the cause-$u$ treatment effect changes with time since treatment initiation.  

This manuscript is focused on characterizing possible changes in a treatment effect of interest over both calendar time and time since treatment initiation.  
Specifically, interest lies in assessing a marginal treatment effect (such as $\phi_j(k,u)$) at every time point in every trial, i.e., for all pairs $(j,k) \in \mathcal{W}$, where $\mathcal{W}=\{(j,k):j\in \{0,1,...,m\}, k \in \{1,2,...,\kappa_j\}\}$.
Note, however, that differences in $\phi_j(k,u)$ across emulated trials may be attributable to variation in covariate distributions across the sequence of trial-eligible populations. 
In particular, for two distinct trials $j$ and $j^\prime$, $\phi_j(k,u)$ may not equal $\phi_{j^\prime}(k,u)$ if $dF_X(\boldsymbol{x}\mid E_j=1)\neq dF_X(\boldsymbol{x}\mid E_{j^\prime}=1)$, even when $F_j^{\overline0}(k, u, \boldsymbol{x})=F_{j^\prime}^{\overline0}(k, u, \boldsymbol{x})$ and $F_j^{\overline1}(k, u, \boldsymbol{x})=F_{j^\prime}^{\overline1}(k, u, \boldsymbol{x})$ in every stratum $\boldsymbol{x}$.  

To provide insight into changes in treatment effects over calendar time that cannot be attributed to temporal variations in covariate distributions, it may be desirable to standardize trial-specific treatment effects such that the distribution of baseline covariates is the same across trials.  
Here, standardization to the covariate distribution of trial-0-eligible individuals is considered; alternative choices of standardizing covariate distribution can be accommodated analogously.
Specifically, define the standardized cause-$u$ treatment effect at time $k$ of trial $j$ as
\begin{equation}
	\label{p2standardizedEstimand}
	\phi^s_j(k,u) = g\bigg\{
	\int F_j^{\overline0}(k, u, \boldsymbol{x}) dF_X(\boldsymbol{x}\mid E_0=1), 
	\int F_j^{\overline1}(k, u, \boldsymbol{x}) dF_X(\boldsymbol{x}\mid E_0=1)
	\bigg\},  
\end{equation}
In the remainder of the manuscript, the parameter vector $\boldsymbol{\phi}^s(1)$=$( \phi^s_0(1,1),$ $...,$ $\phi^s_0(\tau,1),$ $\phi^s_1(1,1),$ $...,$ $\phi^s_1(\tau-1,1),$ $...,$ $\phi^s_m(1,1),$ $...,$ $\phi^s_m(\tau-m,1))^T$ is taken to be the target estimand.

Alternative estimands could be considered \citep{Young}.  
For example, one could consider the conditional direct effect, i.e., the conditional treatment effect against the event of interest in a counterfactual setting where competing events have (somehow) been eliminated.  
This estimand could be of interest in settings where some plausible, well-defined intervention eliminates competing events.  
However, in many contexts it is difficult to conceptualize what such an intervention might be.  
For example, when death is a competing risk for the event of interest, an intervention that prevents all competing events (i.e., deaths) may be unrealistic.  
Therefore, this manuscript focuses on cause-specific treatment effects, as in (\ref{p2standardizedEstimand}).

\subsection{Analytic cohort}
\label{p2analyticCohort}
Consider emulation of a sequence of trials of the form described in Section~\ref{p2estimands}. 
Each trial in the sequence may be characterized by a common target trial protocol \citep{hernan2025target} specifying the eligibility criteria, treatment strategies, outcomes, follow-up period, causal contrast of interest, and analysis plan.  

Define the analytic cohort to be the set of individuals in the observational database who meet eligibility criteria at calendar time zero, as specified in the target trial protocol.  
For these $n$ individuals, the following variables are derived from the observational database according to target trial protocol specifications.  
Let $T$ denote the calendar time of the event, measured in weeks from calendar time $0$, and let $U \in \{1, ..., \nu\}$ be the event type.  
Suppose that $T$ may be right censored, e.g., due to loss to follow-up in the observational study. 
Let $Q$ denote calendar time of censoring and define $T^*=\text{min}(T, Q)$.  
Let $\Delta=I(T < Q)U$, where $I(\cdot)$ denotes the indicator function, such that $\Delta$ equals the event type $U$ for observations that are not censored and $\Delta=0$ otherwise. 
That is, the event time $T$ and event type $U$ are only observed for individuals who are not censored.  
Let $B_l$ be a measurement of the treatment received at calendar time $l$.  
The observed treatment variables ${\overline{B}_0}$ carry all the information needed to determine ``assignment'' and adherence to the active STS $\overline{z}_j=\overline{1}$ or the control $\overline{z}_j=\overline{0}$ in a given emulated trial $j$ (see Section~\ref{p2emulatedTrials} for more details).  
Let $\boldsymbol{O}_i=(T^*_i, \Delta_i, \boldsymbol{X}_i, \overline{B}_{0 i})$ for $i=1, ..., n$ denote the observed data for the $n$ individuals in the analytic cohort.  
Assume $\boldsymbol{O}_1,...,\boldsymbol{O}_n$ are independent and identically distributed.  
For notational simplicity, the subscript $i$ indexing individuals will often be omitted.  

\subsection{Identifiability}
\label{p2identifiability}	
The target parameter (\ref{p2standardizedEstimand}) is identifiable from the observable random variables under the set of assumptions listed in Appendix~\ref{p2identifiabilityProofs}.  
The identifiability assumptions include no measurement error, no interference, and versions of the positivity, conditional exchangeability, and causal consistency assumptions.

\subsection{Marginal structural models} 
\label{p2modelSpecification} 
To facilitate interpretation and inference, additional assumptions might be considered
about the possible dependence of the CCIFs on calendar time and time since treatment initiation.  
Define the discrete time conditional cause-$u$ potential hazard under $\overline{z}_j=\overline{1}$ at time $k$ of trial $j$ as
$\lambda_j^{\overline{1}}(k, u, \boldsymbol{x})=P(T^{\overline{z}_j=\overline{1}} = j+k, U^{\overline{z}_j=\overline{1}}=u \mid T^{\overline{z}_j=\overline{1}} \geq j+k, E_j=1, \boldsymbol{X}=\boldsymbol{x})$, 
and similarly define 
$\lambda_j^{\overline{0}}(k, u, \boldsymbol{x})=P(T^{\overline{z}_0=\overline{0}} = j+k, U^{\overline{z}_0=\overline{0}}=u \mid T^{\overline{z}_0=\overline{0}} \geq j+k, E_j=1, \boldsymbol{X}=\boldsymbol{x})$.  
The CCIFs can be expressed in terms of the cause-specific hazards and the overall survival function, i.e., 
\begin{equation} 
	\label{p2CIFidentity}
	F_j^{\overline{a}}(k,u,\boldsymbol{x})=\sum_{r=1}^k \lambda_j^{\overline{a}}(r, u,\boldsymbol{x}) S_j^{\overline{a}}(r-1,\boldsymbol{x})
\end{equation}
for $a \in \{0,1\}$, where $S_j^{\overline{a}}(0,\boldsymbol{x})=1$ and  $S_j^{\overline{a}}(r,\boldsymbol{x})$=$\prod_{d=1}^r\{1-\sum_{v=1}^{\nu}\lambda_j^{\overline{a}}(d,v,\boldsymbol{x})\}$ \citep{Schmid}.   

Plugging the right side of (\ref{p2CIFidentity}) into (\ref{p2standardizedEstimand}) with $u=1$ yields an expression for $\phi^s_j(k,1,\boldsymbol{x})$ that depends only on the cause-specific potential hazards $\lambda^{\overline a}_j(k,u,\boldsymbol{x})$ for $a \in \{0,1\}$ and $u=1, ..., \nu$.  
Following \citet{tutz1995}, a multinomial marginal structural model \citep[MSM;][]{RobinsMSM2000} is assumed for the cause-specific conditional hazards, which allows the hazards to depend on calendar time, time since treatment initiation, or both.  
In particular, suppose for $u=1, ..., \nu,$ that
\begin{align}
	\label{p2calTimeTerms}
	\lambda_j^{\overline{a}}(k,u,\boldsymbol{x})=&\exp\{\eta_u(j,k,a,\boldsymbol{x})\}/\big[1+\sum\nolimits_{v=1}^\nu \exp\{\eta_v(j,k,a,\boldsymbol{x}) \}\big],
\end{align} 
where
\begin{equation*}
\eta_u(j,k,a,\boldsymbol{x})=
\alpha_{u0} + 
\boldsymbol{\alpha}_{u1}\boldsymbol{f}_{\!\!u1}(\boldsymbol{x}) + 
 \boldsymbol{\alpha}_{u2}\boldsymbol{f}_{\!\!u2}(j+k)  +
a \{ 
	\alpha_{u3} + 
	\boldsymbol{\alpha}_{u4} \boldsymbol{f}_{\!\!u3}(k) +  
	\boldsymbol{\alpha}_{u5}\boldsymbol{f}_{\!\!u4}(j+k)
	\},	          
\end{equation*}
$\boldsymbol{f}_{\!\!u1}(\cdot)$, $\boldsymbol{f}_{\!\!u2}(\cdot)$, $\boldsymbol{f}_{\!\!u3}(\cdot)$, and $\boldsymbol{f}_{\!\!u4}(\cdot)$ are column vectors of user-specified functions and $\boldsymbol{\alpha}_u=(\boldsymbol{\alpha}_{u1}, ..., \boldsymbol{\alpha}_{u5})$ are unknown cause-specific parameters.  
Under model (\ref{p2calTimeTerms}), the counterfactual hazards corresponding to $\overline{z}_j=\overline{0}$ are a function of calendar time only, i.e., the hazard under the control treatment does not depend on time spent in a hypothetical trial.  
On the other hand, model (\ref{p2calTimeTerms}) allows the cause-$u$ counterfactual hazard under $\overline{z}_j=\overline{1}$ to vary over both time scales, provided that $\boldsymbol{\alpha}_{u4} \neq \boldsymbol{0}$ and at least one of $\boldsymbol{\alpha}_{u2}$ or $\boldsymbol{\alpha}_{u5}$ is non-zero.  
Additional terms containing products between $\boldsymbol{x}$ and $a$ or $\boldsymbol{x}$ and time could be considered.  
For example, a product term between treatment and age would allow the cause-$u$ linear predictor when treated to vary linearly with age. 
Model (\ref{p2calTimeTerms}) may involve a large number of parameters, particularly if $\nu>2$.  
More parsimonious models could be considered in such settings.  
For example, one could assume that some subset of the parameters in $\boldsymbol{\alpha}_u$ are shared across two or more causes.  

\subsection{NTE IP weighted estimator}
\label{p2estimationMethod}
A standardized NTE estimator of (\ref{p2standardizedEstimand}) can be constructed in two steps.  
The first step, described in Section~\ref{p2emulatedTrials}, entails converting the analytic cohort dataset described above into a NTE analysis dataset. 	 
The second step, detailed in Section~\ref{p2estimation}, involves estimating the CCIFs by fitting a weighted regression model for the conditional cause-specific outcome hazards using the NTE analysis dataset and 
then standardizing the estimated CCIFs by the empirical distribution of $\boldsymbol{X}$ in the analytic cohort.

\subsubsection{Nested trial emulation analysis dataset}
\label{p2emulatedTrials}
Each individual in the analytic cohort contributes one set of repeated measurements to the NTE analysis dataset per trial for which they are eligible.  
Recall that the analytic cohort consists of all individuals who meet eligibility criteria at calendar time zero.  
Individuals remain eligible for each subsequent trial $j$ if they (i) remain on-study and free of an event of any type and (ii) have not yet received the active treatment at calendar time $j$. 	
Thus, $E_0=1$ and $E_j=I(T^*>j, \underline{Z}_j=\overline{0})$ for $j=1,..., m$.  
It follows that individuals may appear in the control group of multiple trials, provided that they continue to meet eligibility criteria, but in the treatment group of at most one trial.  

For a trial-$j$-eligible individual, ``assignment'' and ``adherence'' to an STS are determined by observed treatment histories according to the STS specifications in the target trial protocol.  
An individual with $E_j=1$ is assigned to the active group in trial $j$ if $Z_{j+1}=1$ and assigned to the control group if $Z_{j+1}=0$.    	
If and when an individual in the control group of a given trial initiates treatment, they are artificially censored \citep{RobinsFinkelstein}.  
Likewise, individuals in the active group are censored if and when they discontinue the active STS.  
To accommodate this setup, $Z_l \in \{0,1,2\}$ can be derived from the observed treatment variables $\underline{B}_l=(B_1, ..., B_l)$, where here and below underbars denote calendar-time variable histories.  
Assume throughout that the mapping from $\underline{B}_l$ to $Z_l$ ensures that $Z_l$ is monotonically increasing across $l$.  
Particularly, $Z_l=0$ if $\underline{B}_l$ is compatible with the control STS through calendar time $l$; $Z_l=1$ if $\underline{B}_l$ is compatible with the control STS through some calendar time $j<l$ and the active STS between calendar times $j+1$ and $l$ inclusive; and $Z_l=2$ otherwise.  
An example is provided below.  

For certain target trials, the treatment variable recorded in the observational database (i.e., $B_l$) may be a time-varying binary indicator which directly coincides with the treatment strategy of interest.  
In such cases, assignment and adherence to strategies ``always treat'' ($\overline{Z}_j=\overline{1}$) and ``never treat'' ($\overline{Z}_j=\overline{0}$) is straightforward.  
In other cases, by defining $Z_l$ as a coarsening of observed treatment variables $B_l$, it is possible to express a broad class of longitudinal treatment strategies \citep[referred to as ``representative interventions'' by][]{Young2019} in the form $\overline{z}_j=\overline{1}$, which allows such treatment strategies to be analyzed within the NTE framework considered here.

For example, suppose the active STS is ``exercise at least 120 minutes per week through calendar time $\tau$'' and the available observational database contains variable $B_l$, the number of minutes spent exercising during week $l$.   
Consider a hypothetical individual with observed data over five weeks $\underbar{B}_5=(90, 60, 180, 150, 90)$.  
These data can be coarsened to $\underbar{Z}_5=(0,0,1,1, 2)$ using the above STS specification.  
If the individual meets eligibility criteria for trial 0 and remains on-study and free of all events through calendar time 5, they would be enrolled into the control group of trials 0 and 1, and into the active group of trial 2.  
Their trial-0 and trial-1 records would be artificially censored due to noncompliance when they initiate the active STS.  
The trial 2 record would be censored when they ``go off'' the active STS.  

\subsubsection{Estimation procedures}
\label{p2estimation} 
In general, to consistently estimate a per-protocol effect in settings with nonadherence and loss to follow up, IP weighting can be used to adjust for confounding \citep{RobinsMSM2000} and selection bias arising from differential censoring \citep{RobinsFinkelstein}.  
Below, an IP weighted estimator of the CCIFs is proposed where estimated hazards of censoring due to nonadherence and loss to follow up are used to construct the weights. 
For $a \in \{0,1\}$, let 
$\lambda_j^{Q|O}(k,a,\boldsymbol{x}, \underline{b}_{j+k})
$ 
denote the conditional hazard of being lost to follow up and 
$\lambda_j^{C|O}(k,a, \boldsymbol{x},\underline{b}_{j+k})
$
denote the conditional hazard of noncompliance for STS $\overline{z}_j=\overline{a}$ at time $k$ of trial $j$.  
Let $\lambda_j^Q(k,a)
$, 
and $\lambda_j^C(k,a)
$ denote the corresponding marginal quantities. 
Formal definitions of these quantities are given in Table~\ref{p2hazards}.  
Define the stabilized weight
\begin{equation}
	\label{p2SWjk}
	SW_j(k,a) = R_j(k,a)
	\prod_{r=1}^{k} \dfrac
	{\{1-\lambda^Q_j(r,a)\}\{1-\lambda^{C}_j(r-1,a)\}}
	{\{1-\lambda^{Q | O}_j(r,a,\boldsymbol{X},\underline{B}_{j+r})\}\{1-\lambda_j^{C| O}(r-1,a,\boldsymbol{X},\underline{B}_{j+r-1})\}}
	,		
\end{equation}
where $R_j(k,a)=I\{T^* > j+k-I (\Delta >0), E_j=1, Z_{j+1}=Z_{j+k}=a\}$ is the at-risk indicator for an observed event at time $k$ of trial $j$.  
Each record in the NTE analysis dataset with $Z_{j+1}=a$ is weighted by $\widehat{SW_j}(k,a)$, a plug-in estimator of $SW_j(k,a)$ based on models for the hazards in the right side of (\ref{p2SWjk}).  	
See Appendix~\ref{p2nuisanceModels} for more details.  

To estimate the MSM parameter vector $\boldsymbol{\alpha}=(\boldsymbol{\alpha}_1,..., \boldsymbol{\alpha}_\nu)$, a weighted multinomial model of the form
\begin{equation}
	\label{p2obsDataModel}
	P \{T^* =j+k, \Delta=u \mid R_j(k,a)=1, {Z}_{j+k}=a, \boldsymbol{X}=\boldsymbol{x}\} 
	= \dfrac{\text{exp}\{\eta^*_u(j,k,a, \boldsymbol{x})\}}
	{[1+\sum\nolimits_{v=1}^\nu \text{exp}\{\eta^*_v(j,k,a, \boldsymbol{x})\}]}
\end{equation}
for $(j,k) \in \mathcal{W}$ and $u=1,2,...,\nu$ is fitted to the pooled NTE analysis data via weighted maximum likelihood with weights $\widehat{SW_j}(k, Z_{j+1})$.
The form of  $\eta^*_u(j,k,a,\boldsymbol{x})=\boldsymbol{\alpha}^{\boldsymbol{*}}_u\boldsymbol{f}_{\!\!u}(j,k,a,\boldsymbol{x})$ corresponds to the linear predictor $\eta_u(j,k,a,\boldsymbol{x})$ in the assumed MSM (e.g., (\ref{p2calTimeTerms})).   

The proposed estimator $\hat{\phi}^s_j(k,1)$ can be constructed as follows.  
For each $(j,k) \in \mathcal{W}$, $u \in \{1,...,\nu\}$, and $a \in \{0,1\}$, estimate $\lambda^{\overline{a}}_j(k,u, \boldsymbol{x})$ by $\hat{\lambda}^{\overline{a}}_j(k,u, \boldsymbol{x})=P \{T^* =j+k, \Delta=u \mid Z_{j+k}=a, R_j(k)=1;\boldsymbol{\hat{\alpha}}^{\boldsymbol{*}}_u\}$ and plug $\hat{\lambda}^{\overline{a}}_j(k,u, \boldsymbol{x})$ into (\ref{p2CIFidentity}) to obtain the CCIF estimators $\hat{F}^{\overline{0}}_j(k,1, \boldsymbol{x})$ and $\hat{F}^{\overline{1}}_j(k,1, \boldsymbol{x})$, where $\boldsymbol{\hat{\alpha}}^{\boldsymbol{*}}_u$ is the weighted maximum likelihood estimator of $\boldsymbol{\alpha}^{\boldsymbol{*}}_u$.  
The proposed estimator of (\ref{p2standardizedEstimand}) is given by
\begin{equation}
	\label{p2estimator}
	\hat{\phi}^s_j(k,1)=g\bigg\{
	n^{-1}\sum_{i=1}^n \hat{F}^{\overline{0}}_j(k,1, \boldsymbol{X_i}),
	{n^{-1}\sum_{i=1}^n \hat{F}^{\overline{1}}_j(k,1, \boldsymbol{X_i})}
	\bigg\}.
\end{equation}
In Appendix~\ref{p2estimationDetails}, it is shown that 
$\boldsymbol{{\hat\phi}}^s(1)=(\hat{\phi}^s_0(1,1), ...,\hat{\phi}^s_m(\tau,1))^T$
is consistent for 
$\boldsymbol{{\phi}}^s(1)$
and asymptotically normal, provided that models for $\lambda^{Q | O}_j(r,\allowbreak a,\boldsymbol{x},\underline{b}_{j+r})$, $\lambda_j^{C| O}(r,a,\boldsymbol{x},\underline{b}_{j+r})$, and $\lambda_j^{\overline{a}}(k,u,\boldsymbol{x})$ for $u \in \{1,...,\nu\}$ are all correctly specified.  
The marginal hazards in the numerator of $SW_j(k,a)$ stabilize the weights; however, consistency of $\boldsymbol{{\hat\phi}}^s(1)$ does not depend on correct specification of models for $\lambda^{Q}_j(r,a)$ and $\lambda_j^{C}(r,a)$.  

The empirical sandwich variance estimator, denoted $\hat{V}\{\boldsymbol{\hat{\phi}}^s(1)\}$, is a consistent estimator for the asymptotic variance ${V}\{\boldsymbol{\hat{\phi}}^s(1)\}$ of $\boldsymbol{{\hat\phi}}^s(1)$.  
Existing software, e.g., \texttt{geex} \citep{Saul} for \texttt{R} or \texttt{delicatessen} \citep{Zivich} for \texttt{Python}, can be used to compute the empirical sandwich variance estimates, which in turn can be used to obtain pointwise Wald-type $(1-\alpha)\%$ confidence intervals (CIs) for ${\phi}^s_j(k,1)$ for each fixed $(j,k)$ pair.

In addition, in some settings it may be of interest to construct confidence bands that provide simultaneous coverage at the $(1-\alpha)$ level of the entire parameter vector of interest $\boldsymbol{\phi}^s(1)$. 
One such approach entails constructing sup-t confidence bands \citep{simultaneous, zivichSupt}, which can be computed by taking the Cartesian product of re-scaled Wald-type CIs for each $(j,k) \in \mathcal{W}$.
Specifically, the sup-t confidence band for $\boldsymbol{\phi}^s(1)$ is given by the Cartesian product
\begin{equation*}
	\prod_{(j,k) \in \mathcal{W}}
\bigg[\hat{\phi}^s_j(k,1) -c_\alpha \sqrt{\hat{V}_j(k)},\hat{\phi}^s_j(k,1) +c_\alpha \sqrt{\hat{V}_j(k)}\bigg]
\end{equation*}
where $c_\alpha$ depends on ${V}\{\boldsymbol{\hat{\phi}}^s(1)\}$ and the desired confidence level $1-\alpha$, and $\hat{V}_j(k)$ is the diagonal entry in $\hat{V}\{\boldsymbol{\hat{\phi}}^s(1)\}$ corresponding to $\hat{\phi}^s_j(k)$.  
In practice, sup-t confidence bands can be constructed using an estimate of $c_\alpha$ obtained via a resampling technique that depends on $\hat{V}\{\boldsymbol{\hat{\phi}}^s(1)\}$.  

\section{Simulation studies}\label{p2simulation}
\subsection{Simulation design}\label{p2simDesign} 
Simulations were conducted to assess the finite-sample performance of the proposed estimators.  
Data were simulated for an observational cohort of $n=50{,}000$ individuals at a series of $\tau=20$ follow-up time points.  
Three baseline covariates were simulated as follows: $X_1 \sim FN(0, 7) + 80$, where $FN(\text{mean}, \text{standard deviation})$ is the folded normal distribution; $X_2 \sim \text{Bern}$[logit$^{-1}\{-0.42 - 0.047 (X_1-\tilde{X_1})\}$]; and $X_3 \sim \text{Bern}$[logit$^{-1}\{0.44 + 0.009 (X_1-\tilde{X_1}) + 0.37 X_2 \}]$, where $\text{Bern}(p)$ is the Bernoulli distribution with mean $p$ and $\tilde{X_1}=85.6$ is the population mean of $X_1$.  
Binary treatment indicators were generated according to $B_1 \sim \text{Bern}\{p_B(1)\}$, where $p_B(l)=$ logit$^{-1}\{-2.64+0.25(l-1)-0.022(l-1)^2 -0.052 (X_1-\tilde{X_1}) + 0.03 X_2 -0.048 X_3\}$.  
For $l \in \{2,...,\tau\}$, $B_l\sim B_{l-1}+(1-B_{l-1})$Bern$\{p_B(l)\}$.  

A set of potential outcome pairs $\{(T^{\overline{Z}_j=\overline{1}}, U^{\overline{Z}_j=\overline{1}}): j \in \{0,...,m\}\} \cup \{(T^{\overline{Z}_0=\overline{0}}, U^{\overline{Z}_0=\overline{0}})\}$ were generated for each individual as follows.  
There were $\nu=2$ event types.  
Potential event times were initialized to $\infty$ and potential event types were initialized to zero.  
Then, for each $j$ in $\{0,..., m\}$, if $T^{\overline{Z}_j=\overline{1}} > l-1$ then $(T^{\overline{Z}_j=\overline{1}},U^{\overline{Z}_j=\overline{1}})$ was updated according to $P(T^{\overline{Z}_j=\overline{1}}=l,U^{\overline{Z}_l=\overline{1}}=u \mid T^{\overline{Z}_j=\overline{1}}>l-1, \boldsymbol{X})=p_u(l)$ where 
$p_1(l)/p_0(l)=\exp(\eta^1_1)$, $p_1(l)/p_0(l)=\exp(\eta^1_2)$, $p_0(l)=1-p_1(l)-p_2(l)$, 
$\eta^1_1=
	-4 
	-0.013 X^*_1 -0.25 X_2 + 0.43 X_3
	+\alpha_{11}l 	
	+ \alpha_{12}l^2 +
	I(l > j) \{
	-2
	+ \alpha_{13}l
	+ \alpha_{14}l^2 
	+ \alpha_{15} (l-j)  
	+ \alpha_{16} (l-j)^2 
	+ 0.05 X^*_1
	\}$, 
	$\eta^1_2=
	-2.5 
	+0.015 X^*_1 +0.1 X_2 + 0.3 X_3
	+.01 l 	
	+ .003l^2 +
	I(l > j) \{
	-0.5
	+ 0.01 X^*_1
	\},$
and $X^*_1=(X_1-\tilde{X_1})$.  
For each $l$ in $\{1,..., \tau\}$, if $T^{\overline{Z}_0=\overline{0}} > l-1$, $(T^{\overline{Z}_0=\overline{0}},U^{\overline{Z}_0=\overline{0}})$ was updated 
analogously, with $\eta^0_1=
	-4 
	-0.013 X^*_1 -0.25 X_2 + 0.43 X_3
	+\alpha_{11}l 	
	+ \alpha_{12}l^2$,
	and $\eta^0_2=
	-2.5 
	+0.015 X^*_1 +0.1 X_2 + 0.3 X_3
	+.01 l 	
	+ .003l^2$. 
Observed event times and types were computed according to $T = I(\underline{B}_{m+1}=\underline{0})T^{\overline{Z}_0=\overline{0}}+\sum_{j=0}^{m} I(\overline{B}_j=\overline1) T^{\overline{Z}_j=\overline1} $ and $U=I(\underline{B}_{m+1}=\underline{0})U^{\overline{Z}_0=\overline{0}}+\sum_{j=0}^{m} I(\overline{B}_j=\overline1) U^{\overline{Z}_j=\overline1} $.

The target estimand was VE, defined as one minus the standardized risk ratio, i.e., $\phi^s_j(k,1)$ in (\ref{p2standardizedEstimand}) with $g(a, b)=1-b/a$.
Three scenarios were considered.  
In scenario 1, the cause-$1$ MSM parameters were $(\alpha_{11}, ..., \alpha_{16})=(0,0,0,0, .02, .005)$.  
In scenario 2, $(\alpha_{11}, ..., \alpha_{16})=(-.01, -.003, .02, .006, 0 ,0)$, and in scenario 3, $(\alpha_{11}, ..., \alpha_{16})$=$(-.01$, $-.003$, $.02$, $.006$, $.02$, $.005)$.  
Under the above specifications, VE in scenario 1 was approximately constant across calendar time but declined over time since treatment initiation.  
In scenarios 2 and 3, VE declined across both time scales, with a precipitous drop in VE over time since treatment initiation under scenario 3.  
True values for $\phi^s_j(5,1)$ for select $j$ and $\phi^s_5(k,1)$ for select $k$ were approximated as follows.  First, $N=10^7$ realizations of $\boldsymbol{X}_i$ were stochastically generated according to the data generating process described above.  
Then, these values were used to compute 
$\phi^s_j(k,1) \approx 1-\big[\sum_{i=1}^N F^{\overline 1}_j(k, 1, \boldsymbol{X}_i)/\sum_{i=1}^N F^{\overline 0}_j(k, 1, \boldsymbol{X}_i)\big]$ according to the true hazard specifications given above. 

For each scenario, $3{,}000$ replications were conducted, and $m+1=13$ trials were emulated from each simulated dataset.  
Each simulated dataset was analyzed using two approaches.  
The first approach, hereafter referred to as the na\"ive approach, treated the competing event as a censoring event; in particular, the standardized estimator described in Section 4 of \citet{demonte} was utilized, with the estimated stabilized weight $\widehat{SW}_j(k)$ used in place of the non-stabilized weight.  
The second approach employed the proposed estimator $\hat{\phi}^s_j(k,1)$.  

Nuisance models under each approach were specified as follows.  
The conditional treatment uptake model was specified to accord with the data generating process, and the marginal treatment uptake model was specified as $P(Z_l=1\mid Z_{l-1}=0)=$  
logit$^{-1}\{\gamma_0 + \gamma_1(l-1)+\gamma_2(l-1)^2\}$ for $l \in \{1,...,\tau\}$, where $(\gamma_0, \gamma_1, \gamma_2)$ are unknown parameters.  
For the proposed approach, the multinomial MSM was specified in accordance with the data generating process.  
Additional model specifications for the na\"ive approach are detailed in Table~\ref{p2specs}.  

For each simulated data and analysis approach, estimates of ${\phi}^s_5(k,1)$ for select $k$ and ${\phi}^s_j(5,1)$ for select $j$ were calculated along with estimated standard errors and corresponding pointwise 95\% CIs.  
Simultaneous 95\% sup-t confidence bands were also computed for the entire target parameter vector, i.e, for $\boldsymbol{{\phi}}^s(1)$.  

\subsection{Simulation results}
\label{p2simResults} 	
\begin{table}[htbp]
	\centering
	\caption{Simulation study results by scenario across $3{,}000$ replications, $\tau=20$ time points of follow-up, $m+1=13$ emulated trials, and $n=50{,}000$.} 
	\label{p2simResTable}
	\begin{tabular}{ccccccccccc}
		\hline
		& & & \multicolumn{4}{c}{na\"ive} &\multicolumn{4}{c}{proposed} \\
		&  & True & & &  & 95\% CI &  &  &  & 95\% CI\\
		& Estimand  & value &  & ESE$^\ddagger$ & ASE$^\ddagger$ & coverage &  & ESE$^\ddagger$ & ASE$^\ddagger$ & coverage \\
		Scn. & $\phi^s_j(k,u)$ &(\%)  & Bias & $\times10^2$ & $\times10^2$ & (\%) & Bias & $\times10^2$ & $\times10^2$& (\%) \\
		\hline
		1 & $\phi^s_0(5,1)$ & 82.1 & 1.0 & 9.8 & 9.7 & 90 & -0.0 & 9.9 & 9.8 & 95 \\ 
		& $\phi^s_3(5,1)$ & 81.9 & 1.1 & 6.1 & 6.0 & 81 & 0.0 & 6.1 & 6.0 & 95 \\ 
		& $\phi^s_6(5,1)$ & 81.7 & 1.2 & 8.7 & 8.6 & 87 & -0.0 & 8.8 & 8.7 & 95 \\ 
		& $\phi^s_{9}(5,1)$ & 81.4 & 1.4 & 11.8 & 11.7 & 90 & -0.1 & 11.8 & 11.8 & 95 \\ 
		& $\phi^s_{12}(5,1)$ & 80.9 & 1.6 & 15.5 & 15.6 & 91 & -0.1 & 15.3 & 15.3 & 96 \\ 
		\hline
		& $\phi^s_5(1,1)$ & 85.0 & 0.0 & 10.3 & 10.1 & 95 & -0.0 & 10.1 & 10.0 & 95 \\ 
		& $\phi^s_5(4,1)$ & 82.7 & 0.9 & 8.2 & 8.1 & 90 & -0.0 & 8.2 & 8.1 & 95 \\ 
		& $\phi^s_5(8,1)$ & 78.6 & 1.8 & 6.4 & 6.4 & 70 & 0.0 & 6.6 & 6.5 & 95 \\ 
		& $\phi^s_5(12,1)$ & 73.6 & 1.6 & 5.9 & 5.8 & 81 & 0.0 & 5.7 & 5.6 & 95 \\ 
		& $\phi^s_5(15,1)$ & 69.6 & -1.0 & 7.1 & 7.0 & 92 & 0.0 & 5.4 & 5.4 & 95 \\ 
		\hline
		2 & $\phi^s_0(5,1)$ & 82.0 & 1.0 & 9.9 & 9.7 & 91 & -0.0 & 10.0 & 9.9 & 95 \\ 
		& $\phi^s_3(5,1)$ & 77.7 & 1.2 & 5.9 & 5.9 & 85 & 0.0 & 6.0 & 5.9 & 94 \\ 
		& $\phi^s_6(5,1)$ & 69.2 & 1.5 & 7.9 & 7.8 & 91 & -0.1 & 8.0 & 7.9 & 95 \\ 
		& $\phi^s_{9}(5,1)$ & 52.4 & 2.0 & 10.9 & 10.7 & 92 & -0.2 & 10.9 & 10.8 & 95 \\ 
		& $\phi^s_{12}(5,1)$ & 18.3 & 2.7 & 15.7 & 15.6 & 94 & -0.8 & 15.0 & 15.0 & 96 \\ 
		\hline
		& $\phi^s_5(1,1)$ & 79.7 & -0.0 & 9.6 & 9.5 & 95 & -0.0 & 9.5 & 9.3 & 95 \\ 
		& $\phi^s_5(4,1)$ & 74.6 & 1.1 & 7.6 & 7.5 & 91 & -0.0 & 7.5 & 7.5 & 95 \\ 
		& $\phi^s_5(8,1)$ & 66.1 & 1.6 & 6.1 & 6.0 & 87 & -0.0 & 6.1 & 6.1 & 95 \\ 
		& $\phi^s_5(12,1)$ & 56.6 & -1.4 & 6.0 & 5.9 & 92 & -0.0 & 5.5 & 5.4 & 95 \\ 
		& $\phi^s_5(15,1)$ & 50.3 & -9.1 & 6.9 & 6.9 & 32 & -0.0 & 5.3 & 5.2 & 95 \\ 
		\hline
		3 & $\phi^s_0(5,1)$ & 79.9 & 1.0 & 9.1 & 8.9 & 90 & -0.0 & 9.2 & 9.0 & 95 \\ 
		& $\phi^s_3(5,1)$ & 75.0 & 1.1 & 5.6 & 5.5 & 87 & -0.0 & 5.6 & 5.5 & 95 \\ 
		& $\phi^s_6(5,1)$ & 65.5 & 1.3 & 7.4 & 7.3 & 92 & -0.1 & 7.4 & 7.3 & 95 \\ 
		& $\phi^s_{9}(5,1)$ & 46.8 & 1.7 & 10.1 & 10.0 & 93 & -0.3 & 10.1 & 10.0 & 95 \\ 
		& $\phi^s_{12}(5,1)$ & 8.8 & 1.9 & 14.4 & 14.3 & 94 & -0.9 & 13.8 & 13.7 & 95 \\ 
		\hline
		& $\phi^s_5(1,1)$ & 79.1 & -0.0 & 8.7 & 8.6 & 95 & -0.0 & 8.5 & 8.4 & 95 \\ 
		& $\phi^s_5(4,1)$ & 72.3 & 1.0 & 7.0 & 6.9 & 92 & -0.0 & 6.9 & 6.9 & 95 \\ 
		& $\phi^s_5(8,1)$ & 58.0 & 0.7 & 5.6 & 5.5 & 94 & -0.1 & 5.6 & 5.5 & 95 \\ 
		& $\phi^s_5(12,1)$ & 35.7 & -9.5 & 5.3 & 5.3 & 26 & -0.1 & 4.8 & 4.8 & 95 \\ 
		& $\phi^s_5(15,1)$ & 13.9 & -40.1 & 6.3 & 6.2 & 0 & -0.1 & 4.6 & 4.5 & 94 \\ 
		\hline \multicolumn{11}{l}{Abbreviations: ASE, average estimated standard error; ESE, empirical standard error; } \\
		\multicolumn{11}{l}{CI, pointwise confidence interval}\\
		\multicolumn{11}{l}{$^\ddagger$Empirical standard error and average estimated standard error were computed on the}\\
		\multicolumn{11}{l}{log risk ratio scale.  All other quantities were computed on the VE scale.}\end{tabular}
\end{table}

Simulation study results are presented by scenario and analytical approach in Table \ref{p2simResTable}.  
As expected, the proposed estimator (\ref{p2estimator}) exhibited minimal bias, the average estimated standard errors closely approximated the empirical standard errors, and the corresponding pointwise CIs had near nominal coverage across all trials and follow-up times under all scenarios.  
The simultaneous 95\% sup-t confidence band coverage was also near the nominal level for all three scenarios (95\%, 96\%, and 95\%, respectively).  
On the other hand, results under the na\"ive approach, which treats the competing event as a censoring event, often exhibited bias and below-nominal pointwise CI coverage. 
Simultaneous 95\% sup-t confidence band coverage under the na\"ive approach was also low (25\%, 17\%, and 0\% for scenarios 1-3 respectively).  
These findings demonstrate that treating competing events as censoring events can lead to invalid inference.

\section{Application to the Abruzzo COVID-19 vaccine data}
\label{p2DataAnalysis}

\subsection{Data}
This section describes an application of the NTE methods in Section~\ref{p2methods} to individual-level data from the Abruzzo region of Italy \citep{AcutiMartellucci}.  
The dataset contains all persons residing or domiciled in Abruzzo on January 1, 2020 who had not received a positive SARS-CoV-2 swab prior to January 2, 2021 ($N=1{,}279{,}694$).  
Information on age, sex, and risk factors/comorbidities were available for all individuals.  
The date and type of each COVID-19 vaccine dose received between January 2, 2021 and December 18, 2021 were recorded (up to three doses per individual of Pfizer-BioNTech, Moderna, Oxford-AstraZeneca, or Janssen vaccine).  
Calendar dates were recorded for each of the following between January 2, 2021 and February 18, 2022: first SARS-CoV-2 infection (positive reverse transcription polymerase chain reaction test from an accredited laboratory in Abruzzo), first severe COVID-19 disease (requiring hospitalization), and death (with or without positive SARS-CoV-2 swab).

\subsection{Analysis}
The target trial was designed to assess effectiveness of COVID-19 vaccination, compared to remaining unvaccinated, against the composite outcome severe COVID-19 or COVID-19-related death among Abruzzo residents aged 80 years or older.  
The active STS was defined according to recommended vaccine schedules at the time of COVID-19 vaccine rollout in Italy.  
Specifically, the active STS involved obtaining (i) one dose of Janssen vaccine within the first week of the trial or (ii) an initial dose of Pfizer-BioNTech, Moderna, or Oxford-AstraZeneca vaccine within the first week of the trial and a second dose within the recommended time window \citep{CDC,WHOastra}.  
Death from a non-COVID-19 cause was handled as a competing event.  
The target trial protocol for the Abruzzo NTE appears in Table~\ref{p2protocol}.  

Emulated trials were initiated each week from February 15 through May 3, 2021, for a total of $m+1=12$ trials.  
The baseline covariate vector contained: age, sex, hypertension, diabetes, cardiovascular disease, chronic obstructive pulmonary disease, kidney disease, and cancer.  
The 972 individuals ($<1\%$) who were missing date of first vaccine dose (and otherwise would have been eligible for trial zero) were excluded from the analytic cohort because their trial-specific eligibility could not be determined.  
Additional analytic decisions are detailed in \ref{p2dataAnalysisDetails}.  

\citet{demonte} employed a similar NTE approach to estimate VE against severe COVID-19 or COVID-19 related death using the Abruzzo data. 
However, \citeauthor{demonte} treated death from a non-COVID-19 cause as a censoring event instead of as a competing risk. 
The simulation results in Section \ref{p2simResults} demonstrate that treating the competing risk as a censoring event can result in biased inference for cause-specific treatment effects.

\subsection{Results}
\label{daRes}
Of the $n=110{,}623$ individuals who met eligibility criteria for trial zero, $71\%$ received a first COVID-19 vaccine dose by May 9, 2021 (i.e., time zero of the final emulated trial).  
Ninety-seven percent of individuals who received a first dose had vaccination patterns compliant with the active STS.  
Among those who were compliant, $69{,}036$ individuals $(90\%)$ received two doses of Pfizer-BioNTech vaccine, $7{,}250$ $(9\%)$ received two doses of Moderna, $346$ $(<1\%)$ received two doses of Oxford-AstraZeneca, and $43$ $(<1\%)$ received one dose of Janssen. 
There were 433 COVID-19 events (i.e., hospitalizations or deaths) and 507 non-COVID-19-related deaths observed in the analytic cohort between February 15 - December 18, 2021.  

\begin{figure}[ht]
		\centering
		\subfloat[][]{\includegraphics[width=.45\textwidth]{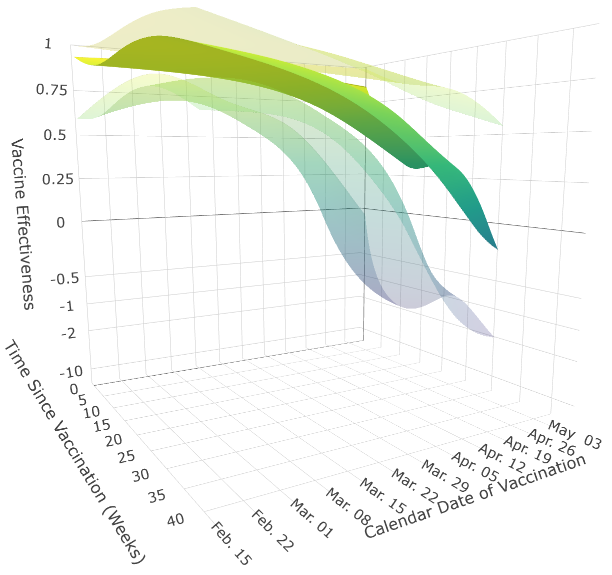}}\quad
		\subfloat[][]{\includegraphics[width=.52\textwidth]{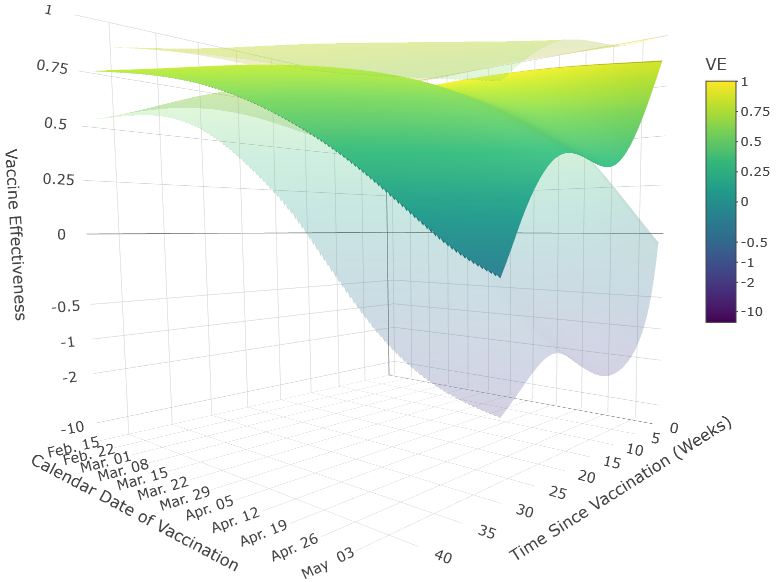}}
		\vspace{8pt}
		\caption{Estimates of VE against severe COVID-19 or COVID-19-related death among Abruzzo residents aged 80 years or older ($n=110{,}623$) between February 15, 2021 and December 18, 2021.  
			Death from a non-COVID-19 cause was handled as a competing event.  
			Estimates were standardized to the covariate distribution of the trial-zero-eligible population.  
			The opaque surfaces depict standardized VE point estimates and transparent surfaces the corresponding 95\% sup-t confidence bands.  Panels (a) and (b) display the same surface from two vantage points.}
		\label{p2contourPlots}
\end{figure}

Figure~\ref{p2contourPlots} displays the estimated VE surface from two viewpoints with corresponding 95\% sup-t confidence bands.    
VE point estimates and $95\%$ pointwise CIs for select trials and times since vaccination are displayed in Table~\ref{p2resTable}.  
In each emulated trial, estimated VE tended to decrease over time since first vaccine dose, although this decrease was relatively modest in the early trials.
For fixed time since first vaccine dose, standardized VE estimates tended to decline as trial number increased.  
This pattern suggests a possible decline in VE over calendar time that is not attributable to variation in the distributions of measured covariates across the emulated-trial populations.  
The reduced precision observed in VE estimates from later trials may be partially due to smaller sample sizes in subsequent studies.

\begin{table}[htbp]
	\caption{Estimates of VE and pointwise 95\% confidence intervals against severe COVID-19 or COVID-19-related death among Abruzzo residents aged 80 years or older ($n=110{,}623$) between February 15, 2021 and December 18, 2021.  
		Death from a non-COVID-19 cause was handled as a competing event.  
		Estimates were standardized to the covariate distribution of the trial-zero-eligible population.  
		Results are presented for select emulated trials and weeks since first dose.  
		The starting date of each trial was as follows: trial $j=0$, February 15, 2021; trial $j=3$, March 8, 2021; trial $j=6$, March 29, 2021; and trial $j=9$, April 19, 2021.}
	\label{p2resTable}
	\centering
	\begin{tabular}{p{2.3cm}p{3cm}p{3cm}p{3cm}p{3cm}}
		\hline
		Weeks since &  \multicolumn{4}{c}{VE estimate, \% (pointwise 95\% confidence interval)}  \\
		first dose ($k$) & $\hat{\phi}^s_0(k,1)$ & 
		$\hat{\phi}^s_3(k,1)$ & 
		$\hat{\phi}^s_6(k,1)$ & 
		$\hat{\phi}^s_9(k,1)$ \\
		\hline
		1 & 97 (87, 99) & 97 (94, 99) & 97 (89, 99) & 96 (82, 99) \\ 
		7 & 84 (66, 92) & 83 (74, 89) & 79 (62, 88) & 65 (18, 85) \\ 
		14 & 85 (71, 92) & 83 (74, 88) & 77 (62, 86) & 61 (19, 81) \\ 
		21 & 85 (73, 92) & 83 (75, 88) & 76 (62, 85) & 59 (22, 78) \\ 
		28 & 85 (73, 92) & 82 (74, 87) & 74 (60, 82) & 50 (16, 70) \\ 
		34 & 84 (73, 91) & 79 (71, 85) & 63 (49, 74) & 19 (-30, 49) \\ 
		\hline
	\end{tabular}
\end{table}

\section{Discussion}
\label{p2discussion}
This manuscript described a NTE method for assessing changes in a causal treatment effect over two time scales in the presence of competing risks.  
A standardized, IP-weighted estimator was proposed which is consistent and approximately normally distributed in large samples.  
In simulation studies, the proposed estimator exhibited low empirical bias and nominal CI and confidence band coverage in multiple scenarios where the true treatment effect varied across calendar time, time since treatment initiation, or both.  
The proposed methods were used to estimate COVID-19 VE in a large cohort of Abruzzo, Italy residents.  

There are various possible avenues for future work that build on the methods described here. 
For example, nonparametric estimation methods could be utilized to relax the need for correctly specified parametric models. 
Comparison of death rates in the Abruzzo dataset with official Italian census data \citep{istat} suggests that the number of deaths in the Abruzzo dataset may have been underreported, such that the results presented in Section~\ref{daRes} should be interpreted with caution.
Future research could consider extensions of methods that allow the outcome to be reported with error \citep{edwards2026risk}. 
Finally, in some settings such as COVID-19 vaccine studies, interference may be present; i.e., the treatment of one individual may impact the outcome of another individual. 
Future research could consider extensions of the NTE methods in this paper that allow for interference between individuals.

\bibliographystyle{apalike} 
\bibliography{VECRarxiv.bib}

\newpage
\appendix

\setcounter{table}{0}
\renewcommand{\thetable}{A\arabic{table}}

\setcounter{section}{0}
\renewcommand{\thesection}{Appendix \Alph{section}}

\setcounter{equation}{0}
\renewcommand{\theequation}{A.\arabic{equation}}

\renewcommand{\thesubsection}{A\arabic{subsection}}
\input{Supplement.tex}

\end{document}

%% file: Supplement.tex
\section*{Appendices}

The following Appendices contain additional details for the article ``Nested trial emulation in the presence of competing risks'' (which is referred to as ``the main text'' in the sequel).  
\ref{methodDetails} includes additional methodological details, and \ref{p2dataAnalysisDetails} contains additional details about the Abruzzo nested trial emulation analysis.  

\section{Methodological Details}
\label{methodDetails}
\subsection{Identifiability}
\label{p2identifiabilityProofs}
The target estimand in~(\ref{p2standardizedEstimand}) of the main text can be identified from the observable random variables.  
Define the non-stabilized IP weight $W_j(k,Z_{j+1})$ as 
\begin{equation}
	\nonumber
	R_j(k,Z_{j+1})
	\prod_{r=1}^{k}\bigg[ \{1-\lambda^{Q | O}_j(r,Z_{j+1},\boldsymbol{X},\underline{B}_{j+r})\}
	\{1-\lambda_j^{C| O}(r-1,Z_{j+1},\boldsymbol{X},\underline{B}_{j+r-1})\}
	\bigg]^{-1}	
\end{equation}
and note that $SW_j(k,Z_{j+1})=W_j(k,Z_{j+1})\prod_{r=1}^k \{1-\lambda^C(r-1,Z_{j+1})\} \{1-\lambda^Q(r,Z_{j+1})\}$.  
For notational brevity, define the following time-varying categorical variables for $(j,k) \in \mathcal{W}$: $Y^{{0}}_j(k)=\sum_{u=1}^{\nu}uI\{T^{\overline{z}_0=\overline{0}} \leq j+k, U^{\overline{z}_0=\overline{0}}=u\}$ if $T^{\overline{z}_0=\overline{0}}  \geq j$; otherwise $Y^{{0}}_j(k)$ is undefined; 
$Y^{{1}}_j(k)=\sum_{u=1}^{\nu}uI\{T^{\overline{z}_j=\overline{1}} \leq j+k, U^{\overline{z}_j=\overline{1}}=u\}$ if $T^{\overline{z}_j=\overline{1}}  \geq j$; otherwise $Y^{{1}}_j(k)$ is undefined; and 
$Y_j(k)=\sum_{u=1}^{\nu}uI\{T^*\leq j+k, \Delta=u\}$ if $T^* \geq j$; otherwise $Y_j(k)$ is undefined.  
Assume the following temporal ordering within each calendar time interval: $(Z_{j+k},I(T^* \leq j+k, \Delta=0) ,Y_j(k) )$.  

The following assumptions are sufficient to identify the target estimand $\phi^s_j(k)$.    
\begin{enumerate}[I]
	\item Variables are measured without error.  
	\label{p2measurement}
	\item An individual's potential outcomes are unaffected by another individuals' treatment history (no interference).  
	\label{p2interference}
	\item $(Y^a_j(k), ..., Y^a_j(\kappa_j)) \perp I(T^* \leq j+k, \Delta=0) \mid 
	\{T^*>j+k-1, Z_{j+1}=...=Z_{j+k}=a, E_j=1, \underline{B}_{j+k}, \boldsymbol{X}\}
	$ for $a \in \{0,1\}$ and $k \in \{1,...,\kappa_j\}$ (ignorable dropout).
	\label{p2exchDropout}
	\item $(Y^a_j(k), ..., Y^a_j(\kappa_j)) \perp Z_{j+k} \mid  
	\{T^*>j+k-1, Z_{j+1}=...=Z_{j+k-1}=a, E_j=1,  \underline{B}_{j+k-1}, \boldsymbol{X}\}
	$ for $a \in \{0,1\}$ and $k \in \{2,...,\kappa_j\}$ (ignorable nonadherence).
	\label{p2exchNoncomp}
	\item $(Y^a_j(1), ..., Y^a_j(\kappa_j)) \perp Z_{j+1} \mid  
	\{ E_j=1,   \boldsymbol{X}\}
	$ for $a \in \{0,1\}$ (conditional exchangeability).
	\label{p2exchTx}
	\item If $E_j=1$ and $I(T^* > j+k, \Delta=0)=1$ then ${Y}_j(k)=\{
	{Y}^{\overline1}_j(k)I(Z_{j+1}=...=Z_{j+k}=1)+{Y}^{\overline 0}_j(k)I(Z_{j+1}=...=Z_{j+k}=0)\}$ 
	for $k \in \{1,..., \kappa_j\}$ (causal consistency).
	\label{p2consistency}
	\item
	\label{p2positivityDropout}
	For $a \in \{0,1\}$ and $k \in \{1,..., \kappa_j\}$, 
	$P\{T^* = j+k, \Delta>0  \mid T^*>j+k-1, Z_{j+1}=...=Z_{j+k}=a, E_j=1, \underline{B}_{j+k}, \boldsymbol{X} \}>0$
	(positivity of non-dropout).
	\item
	\label{p2positivityAdhere}
	For $a \in \{0,1\}$ and $k \in \{2,..., \kappa_j\}$, 
	$P\{Z_{j+k} = a \mid T^*>j+k-1, Z_{j+1}=...=Z_{j+k-1}=a, E_j=1,  \underline{B}_{j+k-1}, \boldsymbol{X}\}>0$ (positivity of adherence).
	\item
	\label{p2positivityTx}
	For $a \in \{0,1\}$, 
	$P\{Z_{j+1} =a \mid E_j=1,  \boldsymbol{X}\}>0$ (positivity of treatment).
\end{enumerate}

Under Assumptions \ref{p2measurement}-\ref{p2positivityTx}, it can be shown that
\begin{equation}
	\label{p2lemma}
		\lambda^{\overline{a}}_j(k,u,\boldsymbol{x})= E[ I\{Y_j(k)=u\} {W}_j(k,a)\mid \boldsymbol{X}=\boldsymbol{x}]/E\{ {W}_j(k,a) \mid \boldsymbol{X}=\boldsymbol{x}\}
\end{equation}
for $a \in \{0,1\}$.
The proof of (\ref{p2lemma}) is fully analogous to that of Lemma A.3 in \citet{demonte}.  
It follows from (\ref{p2lemma}) and (\ref{p2CIFidentity}) in the main text that the target estimand $\phi^s_j(k, 1)$ has the following identification formula:   
	\begin{align*}
		&g\bigg(
		{\int_x \sum_{r=1}^k \dfrac{E[ I\{Y_j(r)=1\} W_j(r,1)\mid\boldsymbol{X}=\boldsymbol{x}]}
			{E\{ W_j(r,1)\mid\boldsymbol{X}=\boldsymbol{x}\}} 
			S_j(r-1,1,\boldsymbol{x})dF_X(\boldsymbol{x}\mid E_0=1)} ,\\
		&{\int_x  \sum_{r=1}^k \dfrac{E[ I\{Y_j(r)=1\} W_j(r,0)\mid\boldsymbol{X}=\boldsymbol{x}]}
			{E\{ W_j(r,0)\mid\boldsymbol{X}=\boldsymbol{x}\}} 
			S_j(r-1,0,\boldsymbol{x})dF_X(\boldsymbol{x}\mid E_0=1)} 
		\bigg),
	\end{align*}
	where $S_j(0,a,\boldsymbol{x})=1$, and $S_j(r,a,\boldsymbol{x})$ equals 
	\begin{align*}
		\prod_{d=1}^r\bigg\{
		1-\sum_{q=1}^{\nu}\big(E[I\{Y_j(d)=q\} W_j(d,a)\mid\boldsymbol{X}=\boldsymbol{x}]/E\{ W_j(d,a)\mid\boldsymbol{X}=\boldsymbol{x}\}
		\big)
		\bigg\}.
	\end{align*}

\subsection{Inverse probability weight estimation}
\label{p2nuisanceModels}
The estimated weight $\widehat{SW_j}(k,a)$ can be constructed using model-based predictions of the loss-to-follow-up and nonadherence hazards.  
Consider the following model for the marginal loss-to-follow-up hazard:
\begin{equation}
	\label{p2margIPCmodel}
	h\{\lambda^Q_{j}(k; \boldsymbol{\beta})\}=
	\boldsymbol{\beta}\boldsymbol{f_{\beta}}(j+k)
\end{equation}
where $h$ is an appropriate link function for a binary outcome (e.g., probit or logit), and $\boldsymbol{f_{\beta}}(j+k)$ is a calendar-time-varying function specified by the analyst.  
Similarly, the conditional loss to follow up hazard can be modeled according to 
\begin{equation}
	\label{p2condlIPCmodel}
	h\{\lambda^Q_{j}(k,\boldsymbol{x}, \underline{b}_{j+k}; \boldsymbol{\xi})\}=
	\boldsymbol{\xi}\boldsymbol{f_{\xi}}(j+k, \boldsymbol{x}, \underline{b}_{j+k}),
\end{equation}
where $\boldsymbol{\xi}$ is a vector of unknown regression parameters, and $\boldsymbol{f_{\xi}}(j+k, \boldsymbol{x}, \underline{b}_{j+k})$ contains user-specified functions of calendar time, covariates, and treatment history.  
Models (\ref{p2margIPCmodel}) and (\ref{p2condlIPCmodel}) are fit using the analytic cohort dataset.  
Note that if (\ref{p2condlIPCmodel}) is a correctly specified parametric model, then (\ref{p2condlIPCmodel}) implies some specific restriction on the form of the marginal hazard $\lambda^Q_{j}(k)$.  
In turn, it may be unlikely that a user-specified model for $\lambda^Q_{j}(k)$ of the form (\ref{p2margIPCmodel}) would conform with such a restriction.  
However, consistency of the proposed estimator $\boldsymbol{\hat{\phi}}^s(1)$ does not require correct specification of (\ref{p2margIPCmodel}), as shown in Appendix~\ref{p2estimationDetails}.  
The maximum likelihood estimators $\boldsymbol{\hat\beta}$ and $\boldsymbol{\hat\xi}$ solve the vector estimating equation $\sum_{i=1}^n\boldsymbol{\psi_{\boldsymbol{\beta}, \boldsymbol{\xi}}}(\boldsymbol{O}_i; \boldsymbol{\beta},\boldsymbol{\xi})=\boldsymbol{0}$, where $\boldsymbol{\psi_{\beta,\xi}}(\boldsymbol{O};\boldsymbol{\beta},\boldsymbol{\xi})$ equals
\begin{flalign*}
	\begin{pmatrix}
		\boldsymbol{\psi_{\beta}}(\boldsymbol{O};\boldsymbol{\beta})\\
		\boldsymbol{\psi_{\xi}}(\boldsymbol{O};\boldsymbol{\xi})
	\end{pmatrix}=
	&\begin{pmatrix}
		\sum_{l=1}^{\tau}
		R^Q_{l}
		\big[I(T^* \leq l, \Delta=0)-
		h^{-1}
		\big\{
		\boldsymbol{\beta}\boldsymbol{f_{\beta}}(l)
		\big\}
		\big]
		\boldsymbol{f_{\beta}}(l)\\
		\sum_{l=1}^{\tau}
		R^Q_{l}
		\big[I(T^* \leq l, \Delta=0)-
		h^{-1}
		\big\{
		\boldsymbol{\xi}\boldsymbol{f_{\xi}}(l, \boldsymbol{X}, \underline{B}_{l})
		\big\}
		\big]
		\boldsymbol{f_{\xi}}(l, \boldsymbol{X}, \underline{B}_{l})\\
	\end{pmatrix}
\end{flalign*}
and $R^Q_l=I(T^* \geq l,Z_l<2)$ is the indicator of being ``at risk'' for loss to follow up at calendar time $l$.  

The marginal and conditional hazards of censoring due to noncompliance can be estimated by modeling the time-varying probability of a change in STS.  
Let $D_l=Z_l-Z_{l-1}$ be a binary variable that takes value 1 if an individual changes STS at calendar time $l$ and takes value 0 otherwise.  
Recalling that $Z_l \in \{0,1,2\}$ is monotonic in $l$, $D_l=1$ when an individual begins the active STS or fails to adhere to the active STS.  
Consider the following marginal model for a change in STS: 
\begin{equation}
	\label{p2margCensmodel}
	h\{P(D_l=1\mid Z_{l-1}=z, R^D_l=1)\}=
	\boldsymbol{\gamma}\boldsymbol{f_{\gamma}}(l,z)
\end{equation}
where $R^D_l=I(T^* \geq l,Z_{l-1}<2)$ is the indicator of being ``at risk'' for a change in STS at calendar time $l$, and $\boldsymbol{f_{\gamma}}(l,z)$ is a time-varying function specified by the analyst.  
Similarly, the conditional probability of a change in STS can be modeled according to 
\begin{equation}
	\label{p2condCensCmodel}
	h\{P(D_l=1\mid Z_{l-1}=z, R^D_l=1, \boldsymbol{X}=\boldsymbol{x}, \underline{B}_{l}=\underline{b}_{l})\}=
	\boldsymbol{\rho}\boldsymbol{f_{\rho}}(l, z,\boldsymbol{x}, \underline{b}_{l}),
\end{equation}
where $\boldsymbol{\rho}$ are unknown parameters, and $\boldsymbol{f_{\rho}}(l, z,\boldsymbol{x}, \underline{b}_{l})$ contain user-specified functions of calendar time, covariates, and treatment history.  
Models (\ref{p2margCensmodel}) and (\ref{p2condCensCmodel}) are also fit using the analytic cohort dataset.  
The maximum likelihood estimators $\boldsymbol{\hat\gamma}$ and $\boldsymbol{\hat\rho}$ are solutions to 
$\sum_{i=1}^n\boldsymbol{\psi_{\boldsymbol{\gamma}, \boldsymbol{\rho}}}\allowbreak(\boldsymbol{O}_i; \boldsymbol{\gamma},\boldsymbol{\rho})=\boldsymbol{0}$, where $\boldsymbol{\psi_{\gamma,\rho}}(\boldsymbol{O};\boldsymbol{\gamma},\boldsymbol{\rho})$ equals
\begin{align*}
	\begin{pmatrix}
		\boldsymbol{\psi_{\gamma}}(\boldsymbol{O};\boldsymbol{\gamma})\\
		\boldsymbol{\psi_{\rho}}(\boldsymbol{O};\boldsymbol{\rho})
	\end{pmatrix}=
	&\begin{pmatrix}
		\sum_{l=1}^{\tau}
		R^D_l
		\big[D_l-
		h^{-1}
		\big\{
		\boldsymbol{\gamma}\boldsymbol{f_{\gamma}}(l,z)
		\big\}
		\big]
		\boldsymbol{f_{\gamma}}(l,z)\\
		\sum_{l=1}^{\tau}
		R^D_l
		\big[D_l	-
		h^{-1}
		\big\{
		\boldsymbol{\rho}\boldsymbol{f_{\rho}}(l, z,\boldsymbol{X}, \underline{B}_{l-1})
		\big\}
		\big]
		\boldsymbol{f_{\rho}}(l, z,\boldsymbol{X}, \underline{B}_{l-1})\\
	\end{pmatrix}.
\end{align*}
The trial-$j$ marginal hazards of nonadherence are given by
\begin{align*}
	\lambda^C_j(k, 0)&=P(D_{j+k+1}=1 \mid Z_{j+k}=0, R^D_{j+k+1}=1 ), &{ \text{ for } k \in \{0,1,...,\kappa_j-1\},} \\
	\lambda^C_j(0, 1)&=1-P(D_{j+k+1}=1 \mid Z_{j+k}=0, R^D_{j+k+1}=1 ),&\text{ and }\\
	\lambda^C_j(k, 1)&=P(D_{j+k+1}=1 \mid Z_{j+k}=1, R^D_{j+k+1}=1 ) ,&{ \text{ for } k \in \{1,2,...,\kappa_j-1\}.}
\end{align*}
The trial-$j$ conditional noncompliance hazards are defined analogously. 

\subsection[Asymptotic distribution of phi hat]{Asymptotic distribution of $\boldsymbol{\hat{\phi}}^s(1)$}
\label{p2estimationDetails}
In this section, it is shown that $\boldsymbol{\hat{\phi}}^s(1)$ is consistent for the target estimand $\boldsymbol{{\phi}}^s(1)$ and asymptotically normal.  
For $a \in \{0,1\}$, let $\boldsymbol{\pi}^a_j=(\pi^a_j(1), \pi^a_j(2), \dots, \pi^a_j(\kappa_j))$ and $\boldsymbol{\pi}^a=(\boldsymbol{\pi}^a_0, \boldsymbol{\pi}^a_1, ..., \boldsymbol{\pi}^a_m)$, where $\pi^a_j(k)=\int F_j^{\overline a}(k, 1, \boldsymbol{x}) dF_X(\boldsymbol{x}\mid E_0=1)$ is the standardized cumulative incidence function for the event of interest.  
Let $\boldsymbol{\phi}^s_j=(\phi^s_j(1, 1), \phi^s_j(2, 1), \dots, \phi^s_j(\kappa_j, 1))$ and $\boldsymbol{\phi}^s=(\boldsymbol{\phi}^s_0, \boldsymbol{\phi}^s_1, ..., \boldsymbol{\phi}^s_m)$.  
The estimator $\boldsymbol{\hat{\theta}}= (
\boldsymbol{\hat\beta},
\boldsymbol{\hat\xi},
\boldsymbol{\hat\gamma},
\boldsymbol{\hat\rho},
\boldsymbol{\hat{\lambda}}^0,
\boldsymbol{\hat{\lambda}}^1,
\boldsymbol{\hat{\pi}}^0,
\boldsymbol{\hat{\pi}}^1,
\boldsymbol{\hat{\phi}}^s)^T$ is the solution to $\sum_{i=1}^n\boldsymbol{\psi_{\theta}}(\boldsymbol{O}_i; \boldsymbol{\theta})=\boldsymbol{0}$, where
\begin{align*}
	\boldsymbol{\psi_{\theta}}(\boldsymbol{O}; \boldsymbol{\theta})&= 
	\begin{pmatrix}
		\boldsymbol{\psi_{\beta, \xi}}(\boldsymbol{O};\boldsymbol{\beta},\boldsymbol{\xi})\\
		\boldsymbol{\psi_{\gamma, \rho}}(\boldsymbol{O};\boldsymbol{\gamma},\boldsymbol{\rho})\\
		\boldsymbol{\psi}_{\boldsymbol{\lambda}^0}\{\boldsymbol{O}; \boldsymbol{\beta},\boldsymbol{\xi}, \boldsymbol{\gamma},\boldsymbol{\rho}, \boldsymbol{\lambda}^0\}\\
		\boldsymbol{\psi}_{\boldsymbol{\lambda}^1}\{\boldsymbol{O}; \boldsymbol{\beta},\boldsymbol{\xi}, \boldsymbol{\gamma},\boldsymbol{\rho}, \boldsymbol{\lambda}^1\}\\
		\boldsymbol{\psi}_{\boldsymbol{\pi}^0}(\boldsymbol{O}; \boldsymbol{\lambda}^0, \boldsymbol{\pi}^0)\\
		\boldsymbol{\psi}_{\boldsymbol{\pi}^1}(\boldsymbol{O}; \boldsymbol{\lambda}^1, \boldsymbol{\pi}^1)\\
		\boldsymbol{\psi}_{\boldsymbol{\phi}^s}(\boldsymbol{\pi}^0,\boldsymbol{\pi}^1) 
	\end{pmatrix} ,\\
	\boldsymbol{\psi}_{\boldsymbol{\lambda}^a}\{\boldsymbol{O}; \boldsymbol{\beta},\boldsymbol{\xi}, \boldsymbol{\gamma},\boldsymbol{\rho}, \boldsymbol{\lambda}^a\}&= 
	\begin{pmatrix}
		\boldsymbol{\psi}_{\boldsymbol{\lambda}^a(1)}\{\boldsymbol{O}; \boldsymbol{\beta},\boldsymbol{\xi}, \boldsymbol{\gamma},\boldsymbol{\rho}, \boldsymbol{\lambda}^a(1)\}\\
		\vdots\\
		\boldsymbol{\psi}_{\lambda^a(\nu)}\{\boldsymbol{O}; \boldsymbol{\beta},\boldsymbol{\xi}, \boldsymbol{\gamma},\boldsymbol{\rho}, \boldsymbol{\lambda}^a(\nu)\}
	\end{pmatrix} ,\\
	%
	%
	%
	%
	\boldsymbol{\psi}_{\lambda^a(u)}\{\boldsymbol{O}; \boldsymbol{\beta},\boldsymbol{\xi}, \boldsymbol{\gamma},\boldsymbol{\rho}, \boldsymbol{\lambda}^a(u)\}
	&=\sum_{j=0}^{m} \sum_{k=1}^{\kappa_j}  SW_j(k, a; \boldsymbol{\beta},\boldsymbol{\xi}, \boldsymbol{\gamma},\boldsymbol{\rho})
	[I\{Y_j(k)=u\}- \lambda^{\overline a }_j(k,u,\boldsymbol{X})],\\
	%
	%
	%
	%
	\boldsymbol{\psi}_{\boldsymbol{\pi}^a}(\boldsymbol{O}; \boldsymbol{\lambda}^a)
	&=\begin{pmatrix}
		\boldsymbol{\pi}^{aT}_0-\boldsymbol{\omega}^a_0(\boldsymbol{O};  \boldsymbol{\lambda}^a) \\
		\vdots \\
		\boldsymbol{\pi}^{aT}_m-\boldsymbol{\omega}^a_m(\boldsymbol{O}; \boldsymbol{\lambda}^a) \\
	\end{pmatrix},\\
	\boldsymbol{\omega}^a_0(\boldsymbol{O};  \boldsymbol{\lambda}^a)
	&=\begin{pmatrix}
		\boldsymbol{\omega}^a_0(1, \boldsymbol{O};  \boldsymbol{\lambda}^a) \\
		\vdots \\
		\boldsymbol{\omega}^a_0(\kappa_j, \boldsymbol{O};  \boldsymbol{\lambda}^a)
	\end{pmatrix},\\
	\boldsymbol{\omega}^a_j(k,\boldsymbol{O};\boldsymbol{\lambda}^a)
	&=
	\sum_{r=1}^k \lambda_j^{\overline{a}}(r, 1,\boldsymbol{X}) S_j^{\overline{a}}(r-1,\boldsymbol{X}),\\
	S_j^{\overline{a}}(0,\boldsymbol{X})&=1, \\ 
	S_j^{\overline{a}}(r,\boldsymbol{X})&=\prod_{d=1}^r\bigg\{1-\sum_{q=1}^{\nu}
	\lambda_j^{\overline{a}}(d, q,\boldsymbol{X})\bigg\}, \\
	\boldsymbol{\psi_{\boldsymbol{\phi}^s}}(\boldsymbol{\pi}^0, \boldsymbol{\pi}^1)
	&=\begin{pmatrix}  
		\boldsymbol{\phi}^{sT}_0-\boldsymbol{g}(\boldsymbol{\pi}^0_0, \boldsymbol{\pi}^1_0) \\
		\vdots \\
		\boldsymbol{\phi}^{sT}_m-\boldsymbol{g}(\boldsymbol{\pi}^0_m, \boldsymbol{\pi}^1_m) \\
	\end{pmatrix},\\
	\boldsymbol{g}(\boldsymbol{\pi}^0_j, \boldsymbol{\pi}^1_j)&=(g\{\pi^0_j(1), \pi^1_j(1)\}, ..., g\{\pi^0_j(\kappa_j), \pi^1_j(\kappa_j)\})^T.
\end{align*}  

Note that the score functions $\boldsymbol{\psi_\rho}$ and $\boldsymbol{\psi_\xi}$ are unbiased \citep{McCullaghNelder}, i.e.,  $E\{\boldsymbol{\psi_\rho}(\boldsymbol{O}$;$\boldsymbol{\rho})\}$=$\boldsymbol{0}$ and  $E\{\boldsymbol{\psi_\xi}(\boldsymbol{O}$;$\boldsymbol{\xi})\}$=$\boldsymbol{0}$.  
To see that $\boldsymbol{\psi_{\lambda^a}}$ is unbiased, observe that
\begin{align}
	E&\bigg[\sum_{j=0}^{m}  \sum_{k=1}^{\kappa_j}  
	SW_j(k,a)
	[I\{Y_j(k)=1\}- \lambda_j^{\overline a}(k, u, \boldsymbol{X})] \bigg]\nonumber\\
	\label{p2equals}
	=&\sum_{j=0}^{m} \sum_{k=1}^{\kappa_j}  \bigg(
	E [ SW_j(k,a)
	I\{Y_j(k)=1\}]-
	E \bigg[SW_j(k,a) 
	\dfrac
	{E\{Y_{j}(k)W_j(k,a)\mid \boldsymbol{X}\}}
	{E\{W_j(k,a)\mid \boldsymbol{X}\}}
	\bigg]\bigg)\\
	=&\sum_{j=0}^{m} \sum_{k=1}^{\kappa_j}  E_X\bigg(
	E [ SW_j(k,a)
	I\{Y_j(k)=1\}\mid \boldsymbol{X} ]-
	\label{p2iterexp}
	\dfrac{E\{Y_{j}(k)W_j(k,a)\mid \boldsymbol{X}\}}
	{E\{W_j(k,a)\mid \boldsymbol{X}\}}
	E \{SW_j(k,a) \mid \boldsymbol{X}
	\}\bigg)\\
	\nonumber
	=&\sum_{j=0}^{m} \sum_{k=1}^{\kappa_j} 
	\bigg[\prod_{r=1}^k \{1-\lambda^C_j(r,a)\}\{1-\lambda^Q_j(r,a)\}\bigg]\\\nonumber
	&E_X\bigg(
	E [ W_j(k,a)
	I\{Y_j(k)=1\}\mid \boldsymbol{X} ]-
	\dfrac{E\{Y_{j}(k)W_j(k,a)\mid \boldsymbol{X}\}}
	{E\{W_j(k,a)\mid \boldsymbol{X}\}}
	E \{W_j(k,a) \mid \boldsymbol{X}\}
	\bigg)\\
	=&\boldsymbol{0}, \nonumber
\end{align}
where (\ref{p2equals}) holds by linearity of expectation and Lemma~\ref{p2lemma}, 
and (\ref{p2iterexp}) holds by iterated expectation.  
Note that the final equality holds if $\lambda^C_j(k,a)$ and $\lambda^Q_j(k,a)$ are replaced by arbitrary functions of $(k,a)$ taking values in the closed interval $[0,1]$.  
Therefore, the estimating equation $\boldsymbol{\psi_{\lambda^a}}$ is unbiased, provided that models (\ref{p2condCensCmodel}) and (\ref{p2condlIPCmodel}) are correctly specified, even if models (\ref{p2margCensmodel}) and (\ref{p2margIPCmodel}) are misspecified. 
Since the estimating equation is unbiased, it follows that, under certain regularity conditions \citep{StefanskiAndBoos}, $\boldsymbol{\hat{\theta}}$ is consistent for $\boldsymbol{{\theta}}$ and asymptotically normal.
The asymptotic variance of $\boldsymbol{\hat \theta}$ can be consistently estimated \citep{StefanskiAndBoos} using the sandwich variance estimator 
$\widehat{V}_n(\boldsymbol{\hat\theta})={A}({\boldsymbol{\hat \theta}})^{-1} {B}({\boldsymbol{\hat \theta}})\{{A}(\boldsymbol{\hat \theta})^{-1}\}^T$, where
${A}({\boldsymbol{\hat \theta}})=n^{-1}\sum_{i=1}^n\{-\dot{\boldsymbol{\psi}}(\boldsymbol{O}_i; \boldsymbol{\hat \theta})\}$,
${B}({\boldsymbol{\hat \theta}})=n^{-1}\sum_{i=1}^n[{\boldsymbol{\psi}}(\boldsymbol{O}_i; {\boldsymbol{\hat \theta}}) \{{\boldsymbol{\psi}}(\boldsymbol{O}_i; \boldsymbol{\hat \theta})\}^T]$, and 
$\dot{\boldsymbol{\psi}}(\boldsymbol{O}_i$;
$\boldsymbol{\hat\theta})=$
$\{\partial{{\boldsymbol{\psi}}}(\boldsymbol{O}_i$; $\boldsymbol{\theta})/\partial{\boldsymbol{\theta}}\}\big\rvert_{\boldsymbol{\theta}=\boldsymbol{\hat \theta}}$.
Pointwise Wald-type CIs for $\phi^s_j(k)$ can be constructed using the variance estimator $\widehat{V}_n\{\hat{\phi}^s_j(k)\}$, given by the diagonal element of $\widehat{V}_n(\boldsymbol{\hat\theta})$ corresponding to $\hat{\phi}^s_j(k)$. 

\section{Additional details about the Abruzzo nested trial emulation analysis}
\label{p2dataAnalysisDetails}
This section provides additional details about the statistical analyses in Section~\ref{p2DataAnalysis} of the main text.  
Let $X_1$ represent (continuous) age at baseline (i.e., at calendar time $l=0$), $X_2$ sex at birth, and $X_3, ..., X_8$ binary variables for prior cancer, chronic obstructive pulmonary disease, cardiovascular disease, diabetes, hypertension, and kidney disease, respectively.  
Comorbidity variables ($X_3,..., X_8$) were derived from diagnostic codes appearing in COVID-19 or copay exemption databases or hospitalization discharge abstracts (from the last 10 years) \citep{AcutiMartellucci}.  
The model for the conditional nonadherence hazard was specified as in (\ref{p2condCensCmodel}) with a logit link function $h$ and the following linear predictor:
\begin{align*}
&\boldsymbol{\rho}_0\boldsymbol{f}_{\!\!\boldsymbol{\rho}_0}(l, \boldsymbol{x})+
{\rho_1}I(z=1)+{\rho_2}I(z=2)+
{\rho_3}I(z=1, b_v=1, k<k^{min}_{1}) + \\ 
&{\rho_4}I(z=1, b_v=2, k<k^{min}_{2}) + \\
&{\rho_5}\{I(z=1, b_v=1, k^{min}_{1}\leq k \leq k^{max}_{1}) + I(z=1, b_v=2, k^{min}_{2}\leq k \leq k^{max}_{2})\}+\\
&{\rho_6}I(z=1, b_v=3, k<k^{min}_{3}) +
{\rho_7}I(z=1, b_v=3, k^{min}_{3}\leq k \leq k^{max}_{3}),
\end{align*}
where $B_l$ is the brand of COVID-19 vaccine received at calendar time $l$, coded as 0) no dose, 1) Pfizer-BioNTech, 2) Moderna, 3) Oxford-AstraZeneca, 4) Janssen; $b_v$ is the brand of the first vaccine dose received; $k^{min}_{b}$ and $k^{max}_{b}$ represent the trial time points at which the grace period for the second dose of vaccine brand $b$ begins and ends, respectively; and $\boldsymbol{f}_{\!\!\boldsymbol{\rho}_0}$ is a column vector including restricted cubic spline (RCS) functions of calendar time and sample-mean-centered $x_1$, binary variables $x_2$, ..., $x_8$, and all two-way interactions.  
All RCS functions were specified with knots at the 5th, 35th, 65th, and 95th percentiles \citep{HarrellTextbook}.  
The model for the marginal nonadherence hazard was specified analogously, except terms containing covariates were removed.  
The multinomial MSM for the conditional, cause-specific outcome hazards was specified according to (\ref{p2calTimeTerms}) in the main text where, for $u \in \{1,2\}$,
$\boldsymbol{f}_{\!\!u1}(\boldsymbol{x})$ is a column vector containing a RCS function for sample-mean-centered $x_1$ and binary variables $x_2, ..., x_8$;     
$\boldsymbol{f}_{\!\!u3}(k)$ is a column vector containing a RCS function for trial time;  
 $\boldsymbol{f}_{\!\!u2}(j+k)$ and $\boldsymbol{f}_{\!\!u4}(j+k)$ are column vectors containing RCS functions for calendar time, and all RCS functions were specified with knots at the 5th, 35th, 65th, and 95th percentiles.

The target trial protocol (Table~\ref{p2protocol}) contains additional specifications detailing the target estimand and statistical analysis for the application in Section~\ref{p2DataAnalysis} of the main text.

\newpage

\begin{center}
	\linespread{1}\selectfont\centering
	\renewcommand{\arraystretch}{1.2}
	\begin{tabularx}{\linewidth}{
			>{\hsize=.35\hsize}X
			>{\hsize=1.30\hsize}X
			>{\hsize=1.33\hsize}X
		}
		\caption{Specification and emulation of a sequence of trials to assess effectiveness of a full course of COVID-19 vaccine between February 15, 2021 and December 18, 2021.}
		\label{p2protocol}\\
		\toprule
		\textbf{}      
		& \textbf{Target trial specification}   
		& \textbf{Target trial emulation} \\
		\midrule
		\endfirsthead
		\toprule
		\textbf{}      
		& \textbf{Target trial specification}   
		& \textbf{Target trial emulation} \\
		\midrule
		\endhead
		\multicolumn{3}{c}{\footnotesize(Table continued on next page)}
		\endfoot
		\bottomrule
		\endlastfoot
		Inclusion criteria
		&Resident of/domiciled in Abruzzo, Italy on January~1, 2020; 
		at least 80 years of age on February~15, 2021; alive at time of enrollment.
		&Same, except vital status is determined from NHS data.
		\\		
		\hline
		Exclusion criteria
		&Positive SARS-CoV-2 RT-PCR test prior to February~15, 2021; severe COVID-19 disease (diagnosed and requiring hospitalization) prior to enrollment; received any COVID-19 vaccine dose prior to enrollment.
		& Same, except SARS-CoV-2 test results, severe COVID-19 diagnosis, and receipt of vaccine doses are determined from NHS data. 
		 \\
		 \hline
		 Treatment regimens		
		 &The active STS is ``receive first COVID-19 vaccine dose within seven days of enrollment, receive second dose by end of the recommended time window (42 days from first dose for Pfizer-BioNTech and Moderna \citep{CDC}; 84 days from first dose for AstraZeneca \citep{WHOastra}; Janssen does not require a second dose), and receive no further COVID-19 vaccine doses''.  The control STS is ``remain unvaccinated through Dec. 18, 2021''.			
		 &Same, except recommended time window for two-dose regimens is coarsened to weeks.
		 \\\hline
		Treatment assignment	
		& At the initial trial visit, eligible individuals will assigned, with equal probability, to the active or control STS.  Those assigned to the active STS will specify their choice of COVID-19 vaccine brand (Pfizer-BioNTech, Moderna, AstraZeneca, or Janssen as available), receive a first dose of the chosen vaccine within seven days, and then receive a second dose according to the corresponding dosing schedule (as described above).  
		& Eligible individuals who got a first COVID-19 vaccine dose in the first week of the hypothetical trial period will be ``assigned'' to the active STS; all others will be ``assigned'' to control.  \\
		Non- compliance
		&Individuals' observations will be censored the first time one of the following occurs:
		
		1. Receipt of any COVID-19 vaccine dose (if assigned to control STS)
		
		2. Failure to receive second dose by the end of the recommended time window (for participants assigned to active regimen who elected to receive Pfizer, Moderna, or AstraZeneca vaccine for their first dose)
		
		3. Receipt of a booster dose of COVID-19 vaccine (a third dose For those who received 2 doses of Pfizer, Moderna, or AstraZeneca or a second dose for those who received one dose of Janssen)
		
		& Same, except censoring status will be updated at weekly hypothetical study visits. 
		\\\hline
		Outcome of   interest 
		& Severe COVID-19 disease (as diagnosed by a specialist physician and requiring hospitalization) or COVID-19-related death 
		& Severe COVID-19 disease (as diagnosed by a specialist physician and requiring hospitalization) or death with a SARS-CoV-2 positive swab documented in National Health Service data\\\hline
		Inter- current event
		& Non-COVID-19-related death 
		& Death without a SARS-CoV-2 positive swab documented in National Health Service data\\\hline
		Follow up
		&Eligibility will be assessed and treatment will be randomly assigned on the first day of each trial.  Participants are followed until the first of the following:
		
		1. Experience of the event of interest
		
		2. Experience of the intercurrent event
		
		3. Discontinuation of assigned vaccine regimen
		
		4. December 18, 2021
		& Same, except:
		
		1. Discontinuation is defined in terms of the regimen an individual was observed to initiate at the start of an emulated trial. 
		
		2. At-risk status will be evaluated at a series of weekly hypothetical ``study visits".  
		\\ 
		Causal contrast      
		& Per-protocol effect, contrast of cause-specific cumulative incidence functions under active versus comparator STS.    
		& Observational analog of the per-protocol effect, contrast of cause-specific cumulative incidence functions under active versus comparator STS.\\\hline
		Analysis plan  
		&Analyses will be analogous to those described in Section~\ref{p2methods}.  Since exchangeability of treatment groups is expected due to randomization, there will be no adjustment for measured confounders.  Inverse probability weighting will be used to adjust for selection bias arising due to differential censoring (i.e., nonadherence).  Estimates and pointwise 95\% CIs for VE across calendar time and time since vaccination will be calculated and reported for each trial.
		& Analyses will be conducted according to methods described in Section~\ref{p2methods}.  Inverse probability weighting will be used to adjust for confounding and differential censoring due to nonadherence. All time variables will be coarsened to weeks.  Specific analytical decisions are detailed in \ref{p2dataAnalysisDetails}.  Estimates and pointwise 95\% CIs for VE across calendar time and time since vaccination will be calculated and reported for each trial.  
	\end{tabularx}
	\footnotesize Abbreviations: NHS, National Health Service; RT-PCR, Reverse transcription polymerase chain reaction
\end{center}

\newpage

\begin{table}
	\caption{Formal definitions of quantities appearing in the weight $SW_j(k,a)$}
	\label{p2hazards}
	\centering
	\renewcommand{\arraystretch}{1}
	\begin{tabular}{lc}
		\hline
		Quantity  & Definition \\
		\hline
		$\lambda_j^{Q|O}(k,a,\boldsymbol{x}, \underline{b}_{j+k})$ &  $\begin{aligned}
			P\{T^* = j+k, \Delta=0 \mid T^*>j+k-1,\\ Z_{j+k}=Z_{j+1}=a, 
			E_j=1, \underline{B}_{j+k}=\underline{b}_{j+k}, \boldsymbol{X}=\boldsymbol{x}\} 
		\end{aligned}$ \\
		&\\
		$\lambda_j^{Q}(k,a)$ &  $
			P\{T^* = j+k, \Delta=0 \mid T^*>j+k-1,Z_{j+k}=Z_{j+1}=a, 
			E_j=1\} 
		$ \\
		&\\
		$\lambda_j^{C|O}(0,a, \boldsymbol{x},\underline{b}_{j-1})$ & 
		$P\{Z_{j+1} \neq a \mid E_j=1, 
		\underline{B}_{j-1}=\underline{b}_{j-1},
		\boldsymbol{X}=\boldsymbol{x}\}$ \\
		&\\
		$\lambda_j^{C}(0,a)$ & 
		$P\{Z_{j+1} \neq a \mid E_j=1\}$ \\
		&\\
		$\lambda_j^{C|O}(k,a, \boldsymbol{x},\underline{b}_{j+k-1}), k>0$ &
		$\begin{aligned}P\{Z_{j+k+1} \neq a \mid T^*>j+k, Z_{j+k}=Z_{j+1}=a, \\
			E_j=1, \underline{B}_{j+k-1}=\underline{b}_{j+k-1},\boldsymbol{X}=\boldsymbol{x}\}
		\end{aligned}$ \\
		&\\
		$\lambda_j^{C}(k,a), k>0$ &
		$P\{Z_{j+k+1} \neq a \mid T^*>j+k, Z_{j+k}=Z_{j+1}=a,
			E_j=1\}
		$ \\
		\hline
	\end{tabular}	
\end{table}

\newpage

\begin{table}
	\caption{Model specifications used in na\"ive analysis}
	\label{p2specs}
	\centering
	\renewcommand{\arraystretch}{1}
	\begin{tabular}{lc}
		\hline
		Quantity  & Linear predictor \\
		\hline
		$\!\begin{aligned}[t]h\{P(T^*=l, \Delta\neq1 \mid T^* \geq l, \\ \underline{Z}_l=\underline{z}_l, \boldsymbol{X}=\boldsymbol{x} )\}
		\end{aligned}$ & 
		$\!\begin{aligned}[t]\zeta_0 + \zeta_1 l+\zeta_2 l^2+\zeta_3 z_{l}+\\
			\zeta_4 (x_1-\tilde{x}_1) + \zeta_5 x_2 + \zeta_6 x_3
		\end{aligned}$
		\\
		&\\
		$h\{P(T^*=l, \Delta\neq1 \mid T^* \geq l )\}$ & 
		$\iota_0 + \iota_1 l+\iota_2 l^2$
		\\
		&\\
		$\!\begin{aligned}[t] h\{P(T^*=l, \Delta=1 \mid T^* \geq l, \\\underline{Z}_l=\underline{z}_l,\boldsymbol{X}=\boldsymbol{x} )\}
		\end{aligned}$ & 
		$\!\begin{aligned}[t]
			\alpha^\dagger_{0}+\alpha^\dagger_{1}l+\alpha^\dagger_{2}l^2 + 
			\alpha^\dagger_{3}(x_1-{\tilde{x}_1})+ \alpha^\dagger_{4}x_2 +
			\\\alpha^\dagger_{7}x_3+
			\alpha^\dagger_{5}z_l+\alpha^\dagger_{6}lz_l+ \alpha^\dagger_{7}l^2 z_l+
			\alpha^\dagger_{8}(l-j)z_l+ 
			\\\alpha^\dagger_{9}(l-j)^2 z_l + 
			\alpha^\dagger_{10}z_l (\boldsymbol{x}_1-\boldsymbol{\tilde{x}}_1)
		\end{aligned}$  
		\\
		\hline
		\multicolumn{2}{l}{
			$h(\cdot)$ is the logit function; $(\zeta_0,...,\zeta_6)$, 
			$(\iota_0, \iota_1, \iota_2)$, and $(\alpha^\dagger_{0},...,\alpha^\dagger_{10})$  are unknown parameters.}
	\end{tabular}	
\end{table}